\documentclass[journal abbreviation, manuscript]{copernicus}
\usepackage{graphicx}
\usepackage{array}
\usepackage{upgreek}
\usepackage[skip=4pt]{caption}

\DeclareUnicodeCharacter{2215}{/}

\newcommand{\beginsupplement}{
        \setcounter{table}{0}
        \renewcommand{\thetable}{S\arabic{table}}
        \setcounter{figure}{0}
        \renewcommand{\thefigure}{S\arabic{figure}}
     }
 \newcolumntype{C}[1]{>{\centering\arraybackslash}p{#1}}

\begin{document}

\nolinenumbers

\title{Instrument intercomparison of in situ water vapor measurements in the UTLS during the ACCLIP  aircraft campaign}

\Author[1]{Carly}{KleinStern}
\Author[2]{Benjamin}{Clouser}
\Author[2]{Adrien}{Desmoulin}
\Author[3]{Glenn}{Diskin}
\Author[4]{David}{Sayres}
\Author[2]{Elisabeth}{Moyer}

\affil[1]{Department of Physics, University of Chicago, Chicago, IL, USA 60637}
\affil[2]{Department of Geophysical Sciences, University of Chicago, Chicago, IL, USA 60637}
\affil[3]{NASA Langley, Hampton, VA, USA 23666}
\affil[4]{Previously: Department of Chemistry and Chemical Biology, Harvard University, Cambridge, MA, USA 02138}

\correspondence{C. KleinStern (cckleinstern@uchicago.edu), E. Moyer (moyer@uchicago.edu)}

\runningtitle{TEXT}

\runningauthor{TEXT}

\received{}
\pubdiscuss{}
\revised{}
\accepted{}
\published{}

\firstpage{1}

\maketitle

\textbf{NOTE}: This manuscript is still being finalized and is being posted in advance of submission to make findings available to the community. Data for an additional paired comparison, on 17 August 2021, when the ACCLIP and DCOTSS aircraft flew wingtip-to-wingtip, are still being processed (the instruments included in the final version will be the Chicago Water Isotope Spectrometer - ChiWIS, the Diode Laser Hygrometer - DLH, the Harvard Herriott Hygrometer - HHH, and Harvard Water Isotopes - HWI). We expect small changes to some data in the final version, including a correction for optical effects in ChiWIS data that will increase $\mathrm{H_2O}$ by at most 1\% (with the largest correction at the lowest altitudes).

\newpage

\begin{abstract}
The small amount of water vapor in the dry upper troposphere / lower stratosphere (UTLS) is important for chemistry and radiation, but measuring it accurately has been challenging.  Airborne science campaigns since the 1990s, often yielded  discrepancies of 10-to-15\% between in situ water vapor instruments. We present here a detailed intercomparison of UTLS water vapor measurements during a recent campaign, the 2022 Asian Summer Monsoon Chemical and Climate Impacts Project (ACCLIP), which reveals much better agreement. We focus on two laser spectrometers carried on NASA's WB-57 aircraft: the Chicago Water Isotope Spectrometer (ChiWIS), which uses a highly reflective optical cavity to increase the optical path length, and the Diode Laser Hygrometer (DLH), an open-path instrument. In the 2022 campaign, paired measurements from the two instruments in the UTLS ( potential temperature $\theta$ > 350 K, or above $\sim$10.3 km)
showed a combined mean percent difference and standard deviation of 0.5 \% and 3.5 \% during flights out of Houston, Texas (HOU22) and Osan, South Korea (OSAN). This level of agreement is, however, not routinely achieved. During the ACCLIP campaign, the instruments still showed several systematic discrepancies, some of them canceling.  
 These values are similar to the -0.4 \% and 6.8 \% difference and standard deviation, respectively, seen during the 2017 StratoClim campaign between ChiWIS and the Lyman-$\upalpha$ FLASH instrument \citep{singer_intercomparison_2022}.
Both ACCLIP instruments also largely agree with contemporaneous profiles from the Microwave Limb Sounder (MLS) on the AURA satellite.
These intercomparisons suggest that consistent measurements are possible even in the dry UTLS region, but achieving them is non-trivial, and campaigns should continue to carry multiple water vapor instruments for validation.

\end{abstract}

\introduction[Introduction]

Water vapor is the single most important greenhouse gas in the Earth's atmosphere, trapping outgoing longwave radiation \citep{jain_role_2013}, and its evaporation and condensation are also the primary mechanisms by which the Earth's surface sheds energy \citep{schneider_water_2010}. Near the cold tropical tropopause, the condensation of water vapor forms high-altitude cirrus that help warm the planet \citep{atlas_aircraft_2023}. In the stratosphere, water vapor both helps control reactivity by production of OH and, over the cold poles, forms ice particles that promote ozone depletion \citep{solomon_depletion_1986}. However, the processes that control atmospheric water vapor remain somewhat uncertain, especially in the dry UTLS, where even small offsets produce systematic errors in relative humidity that could obscure cirrus formation processes \citep{petzold_upper_2017}.
The strong gradients in water vapor in the UTLS mean that process-level understanding requires in situ measurements, but aircraft- and balloon-borne water vapor instruments have frequently disagreed by 10 $\%$ or more \citep{sparc_2000}.
For measurements of water vapor isotopic composition, a relatively new tracer of convective sources of water, discrepancies are even larger, with disagreement among in situ instruments and with remote retrievals \citep{clouser_systematic_2026}. Accurate measurements are therefore essential for process studies.

In situ UTLS water vapor measurements are notoriously difficult and were not made until the 1940s, when Alan Brewer used a manually operated frost-point hygrometer on a balloon to infer the circulation of the stratosphere \citep{brewer_measurement_1948, brewer_evidence_1949}.
The first automated instrument followed in 1949, allowing even higher altitudes to be sampled \citep{barrett_preliminary_1949}, and the modern era of UTLS water measurements began in 1979, when a NASA U-2 aircraft carried a Lyman-$\alpha$ photofragment fluorescence hygrometer (Ly-$\alpha$) into the stratosphere \citep{kley_measurement_1978}.
While simple and lightweight frost-point hygrometers continued to be used on balloons, the new high-altitude aircraft campaigns largely relied on Ly-$\alpha$ instruments and, from the 1990s, tunable diode laser absorption spectrometers (TDLAS). As the number of aircraft and balloon campaigns ramped up, it became increasingly clear that UTLS water vapor instruments often disagreed. By 1999, scientists were documenting these disagreements through paired comparisons on field campaigns, broader comparisons to satellite remote measurements, and eventually formal blind intercomparisons under controlled laboratory conditions (Table \ref{tab:past_measurements}).  Of the three primary in situ technologies used for measuring UTLS water vapor -- frost point, Ly-$\alpha$, and TDLAS -- the frost point instruments were often the driest, but the instrument differences were not constant over time, making both calibration and diagnosis difficult. The best cross-instrument agreement since 1999 occurred in the 2017 StratoClim campaign, when three in situ water instruments yielded agreement within 1.9 \% and the two vapor-only instruments agreed to -0.4 \% (for water vapor $<10$ ppmv; 0.7 \% in-cloud and -1.4 \% in clear sky) \citep {singer_intercomparison_2022}, but as late as 2022, the chamber-based AquaVIT-4 intercomparison showed discrepancies of 7--8\% \citep{brunamonti_aquavit-4_2025}.

\begin{table}[ht!]
\resizebox{0.9\textwidth}{!}{
\begin{tabular}{||C{4cm}|C{1cm}|C{2.1cm}|C{3cm}|C{3cm}|C{2.5cm}|C{4.5cm}|C{5.2cm}||}
 \hline
Comparison citation & Type (I/S/L) & Campaign  & Instruments & Duration of intercomparison & Conditions & Agreement & Notes \\
\hline
\hline
\cite{hintsa_accuracy_1999} & I &  POLARIS\newline (June -- July) & HWV, JLH & campaign &  0 -- 200 ppmv \newline (13 - 18.5 km) & 5\% $\dagger$
& HWV up to 3\% correction applied to HWV on some flights due to optics degradation; absolute offset of max $\pm$ 0.1 ppmv. \newline $\dagger$ 1\% agreement from 490 -- 540 K\\
\hline
\cite{vay_tropospheric_2000} & I & SONEX \newline POLINAT 2 & DLH, Cryo & campaign & 150 -- 800 ppmv \newline (7.6 -- 10 km) & $\sim$10\% & DLH consistently wetter than Cryo, possibly due to contamination in the laser head and longer Cryo response time; overall improvement from 20\% agreement found previously \\
\hline
\cite{podolske_calibration_2003} & I & SOLVE & DLH, JLH (ER-2 \& DC-8 $\dagger$), HWV &  portion of flight & $\sim$10 ppmv \newline ($\sim$ 11 km) & 7\% &  $\dagger$ 2 ppmv offset between DLH and DC-8 JLH \\
\hline
\cite{ferrare_characterization_2004} & I & AFWEX & DLH, CARL, LASE, Vaisala,  RS80-H, Snow White & campaign & 8 -- 12 km& $3 - 4\%^{\dagger}$ \newline $5\%^{\ddag}$& $\dagger$ LASE and DLH; $\ddag$ CARL and Vaisala; \newline scaling and corrections applied\\
\hline
\cite{gettelman_validation_2004} & I, S & PreAVE  & HWV, JLH,\newline ALIAS, \textbf{AIRS} & campaign &  > $\sim$10 ppmv & 25\% &\\
\hline
\cite{vomel_accuracy_2007} & I & various flights/soundings & \textit{CFH}, \textit{CMDL}, \textit{FLASH-B}, \newline HWV,  Vaisala, \newline \textbf{MLS} & \textit{balloon soundings v.} \newline campaign: sondes \newline flight: aircraft insts.\ & > 10 km & 3\%: CFH, Vaisala \newline 5 -- $10\%^{\dagger}$: CFH, FLASH-B & Large discrepancies between CFH and MLS (MLS drier), \newline CFH and HWV (HWV wetter); \newline $\dagger$ above 15 km \\ \hline
\cite{kiemle_first_2008} & I & TROCCINOX & DIAL, FISH, \newline FLASH & campaign
& 8.3 -- 18 km &  $6^{\dagger}$ -- 9\% & $\dagger$ at 3 -- 4 ppmv\\
\hline
\cite{weinstock_validation_2009} & I, S, L & many -- Tab. 3 of ref. & HWV, HTW, \newline ALIAS, Hoxotope, \newline Harvard ICOS, \textit{CFH}, \textit{CMDL}, \newline \textbf{MLS}, \textbf{HALOE} &campaign  & < 10 ppmv & 5\%: HTW, HWV \newline 10\%: HWV, HALOE \newline $\sim$10\%: CFH and sat. \newline 5\%: all in situ insts. & HWV consistently  1 -- 1.5 ppmv higher than CFH, CMDL, MLS  - better agreement in lab vs flight\\
\hline
\cite{sargent_new_2013} \newline
\cite{rollins_evaluation_2014}  & I & MACPEX & CIMS, HWV,\newline FISH, DLH, HHH \newline ALIAS, \textit{CFH}, \newline \textit{FPH} &campaign & < 8--10 ppmv & $\sim$ 20\% & CFH and FPH (balloon) typically drier than aircraft in situ hygrometers; between 10--150 ppmv: 7--10\% agreement between in situ insts. HHH applied 0.5 ppmv correction.\\
\hline
\cite{davis_assessment_2017} & S & S-RIP & \textbf{MLS}, \textbf{MIPAS}, \newline \textbf{ACE-FTS}, \newline \textbf{SCIAMACHY}  & campaign & trop. UT \newline stratosphere  & 20\% \newline $\sim$5\% & \\
\hline
\cite{kaufmann_intercomparison_2018} & I & ML-CIRRUS &  AIMS, FISH, \newline SHARC, HAI & campaign & > 10 ppmv & 10 -- 15\% & FISH, AIMS differ at  \newline < 10 ppmv \\
\hline
\cite{singer_intercomparison_2022} & I, S & StratoClim & ChiWIS, FISH \newline FLASH, \textit{CFH}, \newline \textbf{MLS} & campaign & < 10 ppmv &  -0.4\% : ChiWIS, FLASH \newline 1.5 -- 22\%: others &  \\
\hline
\cite{brunamonti_aquavit-4_2025} & L & AQUAVIT-4 & AIDA ref. insts. \newline DLH, ALBATROSS, Pico-Light, SAWfPHY & campaign & 2 -- 10 ppmv
\newline > 10 ppmv & 8\% \newline 7\% & multiple blind comparisons \\
\hline
This study & I, S & ACCLIP & ChiWIS, DLH, \newline HHH, HWI, \newline \textit{CFH}, \textbf{MLS} & campaign: 2 insts.\ \newline flight: 4 insts.\ & > 350 K & campaign: 0.5 \% & 4 inst. intercomparison shows more variation\\
\hline
\end{tabular}
}
\vspace{.2cm}
\caption[Summary of past UTLS comparisons (in situ and remote)]{
Summary of major past intercomparisons of UTLS water vapor measurements by in situ and remote instruments. Type I = airborne in situ, S = satellite, L = laboratory. Instrument names are given in plain text if aircraft-borne in situ, italics if balloon-borne, and bold if satellite or other remote instrument. We omit instruments in each reference that did not provide conclusive results. Agreement numbers are the mean instrument difference; the span covers the range of instrument pairs described. While values are given in $\%$, most accuracy issues involve absolute offsets. Most in situ comparisons here are true paired exercises with instruments sampling the same air. Acronyms are defined in Supplementary Tables \ref{tab:inst_acronyms} and \ref{tab:campaigns}.} \label{tab:past_measurements}
\end{table}

\clearpage

Accurately measuring UTLS water remains difficult not only because of the region's inaccessibility (which precludes operator-attended instruments), hostile conditions (1/10th of the surface pressure and temperatures down to -100 C), and low concentrations (often $<$3 ppmv), but also because of its susceptibility to contamination. Because water is a strongly polar molecule and its concentration drops by four orders of magnitude from the Earth's surface to the UTLS, instrument surfaces often shed adsorbed water, producing \textit{absolute offsets}: positive if desorption occurs in an instrument, negative if it occurs in its calibration system. Absolute offsets can also be produced by optical contamination: scattered stray light in a Ly-$\alpha$ instrument produces a high bias, while incoherent or multi-mode light in a TDLAS instrument produces a low bias. TDLAS instruments are also subject to spectral fringing, when back-reflection of coherent laser light produces wavelength-dependent constructive or destructive interference; this effect can produce biases in either direction, which often drift over hours to weeks as optical components shift.
Instruments are also subject to \textit{response bias}, i.e. errors proportional to concentration, usually through problems with empirical calibrations in Ly-$\alpha$ or incorrect line strengths in TDLAS. For open-path TDLAS instruments that measure in widely varying external conditions, incorrect spectroscopic parameters can manifest as complex \textit{pressure- or temperature-dependent biases}. Spectrometers that switch spectral features depending on concentration may also show \textit{concentration-dependent errors}.  In practice, instrument biases often vary from flight to flight during a field campaign, complicating instrument comparisons.

Measurements of the isotopic composition of UTLS water vapor -- the ratio of HDO or H$_2^{18}$O to ordinary H$_2$O, a tracer of cloud processes -- are more challenging and less common. HDO concentrations in the UTLS are about 1000 $\times$ less than unsubstituted water, and for science use, both species must be measured to a few percent accuracy. TDLAS instruments used for this purpose are therefore engineered with longer path lengths and larger line strengths: they replace simple 10-100 pass White or Herriott cells with high-finesse optical cavities that yield effectively 1000s of passes, and replace commercially available 1.37 $\mu$m semiconductor lasers with custom-built lasers that access fundamental absorption bands at 6.7 or 2.7 $\mu$m. Only a handful of instruments have produced successful in situ UTLS isotopic measurements. One of the first attempts was the 2005 Aura Validation Experiment Water Isotope Intercomparison Flight (AVE-WIIF) campaign, which carried several new isotope instruments on the NASA WB-57 aircraft for a 3-flight blind intercomparison exercise out of Houston, TX. Two instruments, Harvard ICOS \citep[TDLAS, ][]{sayres_new_2009} and Hoxotope \citep[Ly-$\alpha$, ][]{st_clair_new_2008},
yielded high-quality data. Reported comparisons covered the free troposphere only (pressure $>100$ mb), since in the dry lower stratosphere, Harvard ICOS showed contamination that decreased with time in each flight.
In the troposphere, paired water vapor measurements differed by 1 \% on average and by 1--2 \% from an accompanying Ly-$\alpha$ hygrometer \citep{hanisco_observations_2007}, and the more difficult HDO measurements differed by 15 \% \citep{st_clair_new_2008}. Isotopic ratio measurements differed by 15 $\permil$ when expressed in $\mathrm{\delta D}$, the per mil difference relative to a standard: $\mathrm{\delta D} = \left(\mathrm{\frac{R}{R_{SMOW}}} -1\right)\times 1000$, where R and $\mathrm{R_{SMOW}}$ are the isotopic ratios HDO/H$_2$O of the sample and Standard Mean Ocean Water, respectively. (In these units, seawater has $\mathrm{\delta D} = 0$ and water completely depleted of HDO has $\mathrm{\delta D} = -1000$.) Both instruments' measured distribution of upper tropospheric $\mathrm{\delta D}$ was also fairly compact (-200 to -700 $\permil$), much more so than in a prior attempt when the ALIAS instrument, flown on the WB-57 out of Florida in 2002, reported UTLS water isotopic ratios ranging from 0 to -900 $\permil$ \citep{webster_water_2003}.

Validation of isotopic measurements is complicated by the fact that all these early in situ instruments have since been decommissioned, and remote instruments remain problematic in the UTLS. \citet{clouser_systematic_2026} showed recently that retrievals of  $\mathrm{\delta D}$ profiles from the primary satellite instrument for water vapor isotopologues, the ACE-FTS Fourier transform infrared spectrometer, are overly depleted above 14 km, by up to $\sim 150 \permil$. Further paired instrument comparisons are needed.
In 2021 and 2022, the ACCLIP (Asian summer monsoon Chemical and CLimate Impact Project) campaign provided an new opportunity for intercomparing in situ water vapor instruments.

\section{Data and methods} \label{sec:campaign_data}
\subsection{Campaigns}

\textbf{ACCLIP.} The primary comparison here involves water instruments carried on the NASA WB-57 aircraft during the ACCLIP campaign out of Houston, TX, and Pyeongtaek, South Korea. The main ACCLIP science goals included understanding 1) how air from within the Asian monsoon anticyclone affects the global UTLS, 2) the radiative effect of the monsoon, and 3) how the monsoon transports water vapor and chemically active species into the stratosphere \citep{pan_asian_2025}. For the WB-57, ACCLIP involved 4 engineering flights out of Houston in 2021 (HOU21); 1 test and 2 science flights out of Houston in 2022 (HOU22); 8 transit flights to and from South Korea; and 15 science flights out of Osan Air Base near Pyeongtaek, South Korea, in July-Aug 2022 (OSAN), sampling monsoon outflow. The WB-57 aircraft largely sampled in the UTLS, with a mean altitude of 15.7 km and a maximum of 19.4 km. The campaign also involved a second long-range research aircraft, the NCAR GV, but it flew at lower altitudes.
ACCLIP science flights were typically $\sim$5 hours long, with test and engineering flights somewhat shorter.
We number flights for each campaign segment as F1, F2, etc.; see Table \ref{tab:campaign_dates} for all flight numbers and dates. Note that our numbering convention differs from that of \cite{pan_asian_2025}.

\textbf{DCOTSS.} The Dynamics and Chemistry of the Summer Stratosphere (DCOTSS) campaign involved science flights of the NASA ER-2 aircraft out of Salina, KS, and Palmdale, CA, in 2021 and 2022, carrying a payload that also included multiple water instruments. DCOTSS science goals included understanding how the North American Monsoon Anticyclone (NAMA) transports chemicals, including short-lived volatile species, into the stratosphere, and the resulting global impacts of this transport \citep{bowman_dynamics_2026}.
The DCOTSS ER-2 aircraft flights were typically higher than those of the ACCLIP WB-57 and involved deliberate and repeated interceptions of plumes originating from overshooting convection. In 2021, the ER-2 was flying out of Salina in August at the same time as the ACCLIP test flights out of Houston. The 2022 deployment covered late May to late June, with the Midwest portion ending just before ACCLIP's Houston deployment began. 9 of the 12 flights out of Salina in 2022 produced water vapor isotopologue data at UTLS altitudes (Table \ref{tab:campaign_dates}).

\begin{figure}[h]
  \centering
  \includegraphics[width=.8\textwidth]{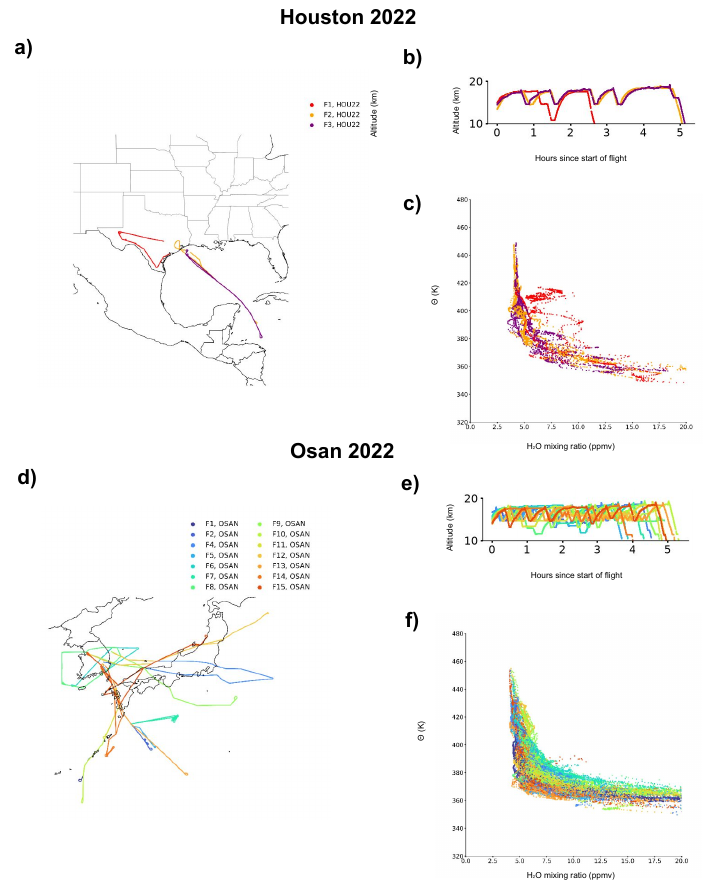}
  \caption[Flight maps, flight altitudes, and water vapor profiles for the 2022 ACCLIP flights used in the ChiWIS/ DLH comparison]{Flight maps, flight altitudes, and water vapor profiles for the 2022 ACCLIP flights used in the ChiWIS/ DLH comparison, for \textbf{a--c}: the Houston, TX engineering and research flights (HOU22), which sampled the North American Monsoon, and \textbf{d--f}:  the Osan, South Korea research flights (OSAN), which sampled outflow from the Asian Monsoon.
  Water vapor here is from ChiWIS. The plume of water at 410 K ($\sim$17.5 km) during HOU22 F1 is the largest encountered at that altitude during the combined ACCLIP and StratoClim (2017) flights.
  In OSAN, the wettest flights between 400 -- 420 K (F11 and F12) reach only $\sim$5.7 ppmv. See \cite{pan_asian_2025} for science objectives of each flight and Fig.\ \ref{fig:supp_flight_alts} for separate altitude diagrams for each flight.}
  \label{fig:maps}
\end{figure}

\clearpage
\subsection{Instruments}
The intercomparison exercises here focus primarily on two aircraft instruments flown in the ACCLIP campaign, but include a total of four aircraft- and balloon-borne in situ water vapor instruments, one aircraft-borne instrument that provides state variables, and satellite measurements for large-scale comparisons.
All instruments are described below. Table 2 shows reported accuracy and precision for the aircraft water instruments.

The \textbf{Chicago Water Isotope Spectrometer (ChiWIS)}, part of the ACCLIP WB-57 payload, is a cavity-enhanced 2.647 $\mu$m tunable diode laser spectrometer that samples air through a rear-facing inlet and uses integrated cavity output spectroscopy (ICOS) with off-axis alignment to produce an effective pathlength of $\sim$7 km \citep{clouser_airborne_2025}. The instrument conservatively uses large-diameter mirrors in the cavity to minimize optical interference, with a measured turnover time of 0.5 seconds.
To increase its dynamic range, the retrieval uses two different $\mathrm{H_{2}O}$ spectral features depending on the mixing ratio, using the ``big'' 3777.949 $\mathrm{cm^{-1}}$ line below 20 ppmv and the ``medium'' 3777.44 $\mathrm{cm^{-1}}$ line in wetter conditions. All HDO measurements are made with the 3776.9 $\mathrm{cm^{-1}}$ line.
ChiWIS first flew in the 2017 StratoClim campaign out of Kathmandu, Nepal, on the M-55 Geophysica aircraft \citep{singer_intercomparison_2022}. In that campaign, a substantial background `pedestal' of incoherent light was removed in post-processing via laboratory calibration. By ACCLIP, this background was almost entirely eliminated with a narrowband filter. \citep[See Supplementary Material in][]{clouser_airborne_2025}. When mirrors are clean, the residual pedestal correction is equivalent to a change in concentration of $\sim$0.4\% for the ``big'' water line and 0.7 -- 1.4 \% for the ``medium'' line, with the largest effects at the wettest conditions. This correction is not yet applied to the data shown here.
ChiWIS mirror reflectivity is monitored repeatedly during each flight by checking ringdown times. In 2022 ACCLIP, ringdown times gradually decreased to 90 \% of their initial value over the first 14 flights (through OSAN F11), then dropped to 72 \% after a single incident that inadvertently exposed the cell to ambient air.
The change reduced instrument sensitivity and is equivalent to a change in concentration of about $\sim$1/3, but introduced no new systematic errors.
In both campaigns, the instrument valves were opened and closed only in the upper troposphere to minimize exposure to moist air (at 320--350 mb during ACCLIP). For a typical ascent profile, this occurs at $\sim$ 9 km. Because air from the unsealed inlet tubing must be flushed through the system, the first data recorded after valve opening will be wet.

The \textbf{Diode Laser Hygrometer (DLH)}, part of the ACCLIP WB-57 payload, is a compact, open-path 1.4 $\mu$m tunable diode laser absorption spectrometer which creates an optical path between a transceiver and a thin panel of retroreflector material. For ACCLIP, the optical path was limited to approximately 13 m due to the use of instrumentation superpods during that campaign. DLH records data at approximately 100 Hz, but typically reports data at rates up to 20 Hz. Because only a small part of the DLH optical path is internal ($\sim$ 20 cm), the instrument should be much less susceptible to wall contamination, but must still be corrected for absorption by water in the enclosed optical transceiver, which is continuously pressurized with ultrazero air. This effect can vary from flight to flight.
DLH uses three different $\mathrm{H_{2}O}$ spectral features to provide a larger dynamic range, but only one of these, near 7168.4 $\mathrm{cm^{-1}}$, is used throughout the UTLS. DLH operates using line-locked wavelength modulation spectroscopy, to maximize instrument stability and measurement duty cycle. Although multiple harmonics are collected, data processing is conducted primarily with the second harmonic, normalized by the DC component of the signal. Conversion of the normalized 2F signal to mixing ratio requires knowledge of the ambient pressure and temperature as well as spectroscopic parameters for the line being used, the absorption pathlength, and the dynamic tuning behavior of the laser itself. Measurement sensitivity is calculated for a matrix of pressure, temperature, and mixing ratio values that encompass the experimental domain, and this matrix is inverted to facilitate conversion of normalized 2F to mixing ratio for each 100 Hz data point. DLH was originally built in 1995, but the version flown on the WB-57 was first flown in 2008, and has been updated on multiple occasions since. The DLH series of instruments has flown on dozens of campaigns to measure water vapor from multiple aircraft including the DC-8, P-3, Global Hawk, and WB-57 \citep{diskin_open-path_2002}. DLH also participated in the 2022 AquaVIT-4 laboratory intercomparison \cite{brunamonti_aquavit-4_2025}.

The \textbf{Meteorological Measurement System (MMS)} reports state variables including the ambient temperature and pressure measurements needed for the DLH open-path instrument. (ChiWIS uses a temperature-regulated sample cell.) All relative humidities reported here use MMS temperatures. MMS reports at 20 Hz frequency, yielding an effective horizontal resolution of 10 m given the $\sim$200 $\mathrm{ms^{-1}}$ aircraft speed, with reported accuracy of $\pm$ 0.3 K for temperature,
$\pm$ 0.3 mb for pressure,
and $\pm$ 15 m for altitude \citep{scott_meteorological_1990}. MMS has been used on high-altitude research campaigns since 1986; in 2021 and 2022, MMS instruments flew as part of both ACCLIP and DCOTSS.

The University of Colorado \textbf{Cryogenic Frost point Hygrometer (CFH)} was used on 11 weather balloons from Osan Air Base during ACCLIP, sampling water vapor up to 25 -- 30 km, well above the aircraft flight level.
CFH measurements are made with a mirror chilled to a temperature just sufficient to form a thin layer of ice which scatters the light reflected to the detector; the frost point temperature is then converted to a relative humidity using the Goff-Gratch vapor pressure equation, and to a mixing ratio value using pressures from a
sensor with uncertainty of 0.5 mb. The total reported uncertainty in frost point temperature is $\sim$ 0.5 C, which translates to a water vapor uncertainty of 4--9 \% up to the tropopause.
Versions of CFH
have been flown since 2007 \citep{vomel_accuracy_2007}.

 The \textbf{Harvard Herriot Hygrometer (HHH)}, part of the DCOTSS payload, is a closed-path 1.39 $\upmu$m tunable diode laser absorption spectrometer that uses a compact Herriot cell to achieve a 10 m path length. The instrument has reported accuracy of 5 \% (with a 0.2 ppmv offset) and precision of 2 \%  (1 second, 1 $\upsigma$)
\citep{sargent_new_2013}.
HHH had its first deployment in 2011 and has flown on the WB-57 and ER-2. In field operations, HHH is co-mounted with the Lyman-$\alpha$ Harvard Water Vapor (HWV) instrument, but HWV did not report data during DCOTSS.

The \textbf{Harvard Water Isotopes (HWI)} instrument, part of the DCOTSS payload, is a TDLAS instrument that, like ChiWIS, uses the ICOS technique and a 2.7 $\mu$m laser to measure water vapor and its rarer isotopologues. (The earlier Harvard ICOS instrument operated at 6.7 $\upmu$m \citep{sayres_new_2009}). Unlike ChiWIS, HWI measures total water by evaporating condensate in a heated isokinetic inlet; on DCOTSS its science target was plumes originating from overshooting convection. HWI was a new instrument in 2021 and made its first field measurements during that season's DCOTSS flights. It reported data at 10 s and 60 s integration time, with some gaps. HWI did not fly again after DCOTSS and is now decommissioned.

\begin{table}[ht]
    \resizebox{0.9\textwidth}{!}{
    \begin{tabular}{|| c | c c | c | c c | c ||}
    \hline
    Instrument &  \multicolumn{2}{c|}{Reported precision} &  Dynamic range (ppm) &  \multicolumn{2}{c|}{Reported accuracy} & Phase \\ \hline
    & $\mathrm{H_2O}$ & HDO & & $\mathrm{H_2O}$&  HDO & \\
    \hline
   ChiWIS \citep{clouser_airborne_2025}& 3.6 ppbv [5 s] & 82 pptv [5 s]& 1 -- 500+  & $6 \%$ & $15\%$ &vapor \\
      \hline
    DLH \citep{diskin_open-path_2002} & 50 ppbv [1 s] & -- & 1 -- 50,000 & 4 \%  & -- &vapor \\
    \hline
    HWI \dag & 100 ppbv [1 s] & 300 pptv [30 s] & 1 -- 500+ & 10 \%  & 10 \% &total water \\
    \hline
     \hline
\end{tabular}
}
\vspace{10pt}
\caption[Characteristics of the three in situ aircraft water instruments used in this intercomparison that have published instrument descriptions]{Characteristics of the three in situ aircraft water instruments used in this intercomparison that have published instrument descriptions. DLH values are from \cite{podolske_calibration_2003}.  Precisions are typically from laboratory calibrations and may degrade during field performance. If the 5 s ChiWIS H$_2$O precision were rescaled to 1s by $\sqrt{t}$, it would be 8 ppbv. Accuracies for ChiWIS and DLH are calculated as 1$\sigma$ systematic uncertainties from all combined instrument factors including spectroscopic parameters and in reality may be smaller (e.g.\ ChiWIS HITRAN-derived linestrengths are more accurate than their stated uncertainties imply).
\dag From D. Sayres, personal communication.}
\label{tab:intruments_reported}
\end{table}

We compare in situ water vapor measurements to retrievals from the  \textbf{Microwave Limb Sounder (MLS)} an instrument on the NASA Aura satellite, launched in 2004 \citep{livesey_version_2026}.  MLS measures a wide range of chemical species using microwave thermal emission;
profiles of the vertical structure of the atmosphere are created by changing the scan angle. MLS has extensive spatial and temporal coverage, but the resolution is coarser than that of aircraft measurements (1.3 -- 3.6 km vertical and $\sim$170 -- 350 km along-track and 9 km cross-track horizontal resolution). We use the v6 retrieval version, which includes a water vapor correction originally introduced in v5 \citep{livesey_investigation_2021}. For temperature and pressure profiles associated with each retrieval, we use the MLS Derived Meteorological Products (DMP) \citep{manney_mlsaura_2026}, which incorporate the GEOS-5.12.4 operational analysis, as recommended by the MLS team \citep{MSantee}.

\subsection{Methods} \label{sec:methods}
We conduct three intercomparison exercises, one involving paired measurements from in situ instruments and two involving unpaired atmospheric profiles.

\textbf{1. Water vapor during ACCLIP: ChiWIS -- DLH, in situ, paired}

\textit{Data selection.} This comparison covers ACCLIP in situ water vapor measurements. We use all data submitted to the NASA Suborbital Science Data for Atmospheric Composition archive, without additional quality restrictions other than those in the benchmarking exercise described below.
We use all 2022 flights that have final archived data from both instruments: all 3 from Houston (HOU22, 13.1 hours) and 13 from South Korea (OSAN, 82 hours), omitting only F1 (where DLH did not report data due to an aircraft electrical issue) and F3 (where ChiWIS did not report data). We break the OSAN campaign into OSAN1 (F2-F10) and OSAN2 (F11-F15) because of a shift in relative instrument performance around 23 August 2022. We omit test flights from 2021 because some processing techniques were changed between 2021 and 2022.
Data were obtained over a wide range of altitudes, $\sim$9 -- 19.4 km, but we restrict quantitative metrics to the UTLS ($\theta > 350$ K or $\sim$10.3 km, a total of 61.5 hours) or to the stratosphere ($\theta > 380$ K or $\sim$16.3 km, a total of 31.1 hours).
Water vapor values in this region are typically $\sim$ 5--20 ppmv.

\textit{Comparison.} Instruments are compared as paired measurements at 1s intervals. A key requirement for an accurate comparison is harmonizing measurement times, which are affected by both clock offsets and drift and by delay in the ChiWIS inlet tubing. As part of DLH processing,
DLH times are matched to MMS by comparing the fine-scale structures in DLH 100 Hz water vapor with those in MMS 20 Hz temperatures. ChiWIS clock times are then harmonized to DLH by matching the rising edges of selected water features on each flight in 1s data and applying a linear adjustment. This adjustment is largely an offset; the relative clock drift per flight is typically under 1 second.
We then interpolate all data to the DLH 1s time grid.
When constructing binned profiles, we keep only bins with five data points or more. When calculating mean differences between paired measurements, we treat DLH as the reference. Mean fractional differences are calculated by taking $\mathrm{\frac{ChiWIS - DLH}{DLH}} \times \ 100 \%$ for all data points, then averaging. We report values for individual flights and for the major flight groups.

\textit{Benchmarking.} Since neither DLH nor ChiWIS fly with a calibration source, we use in-cloud relative humidity as a benchmark. Aircraft campaigns in the UTLS typically show $\mathrm{RH_{ice}}$ distributions peaked at 100\% when temperatures are $>205$ K \citep{ovarlez_water_2002, kramer_ice_2009}, as do mid-tropospheric campaigns in the N.\ Hemisphere \citep[e.g.][]{petzold_upper_2017}. To determine when the instruments were in cloud, we use the CLOUDFLAG algorithm \citep{dollner_cloud_2024} based on CAPS (Cloud, Aerosol, and Precipitation Spectrometer) aerosol and cloud particle data.
We convert water vapor measurements to RH using MMS temperatures and pressures. All HOU22 flights were clear-air, but every OSAN flight saw cloud particles, with in-cloud periods making up 6 \% of the time when both instruments were collecting data (4.88 hours total) and occurring over nearly the entire altitude range sampled (9.3--17.5 km, or $\theta$ from 341--391 K).

In our benchmarking exercise, we show only UTLS ($\theta > 350$ K) encounters and conservatively impose two other data restrictions: we remove ascents (the first 30 minutes of every flight) and parts of two dives into tropical cyclone Hinnamnor on F14, when some ice particles sublimated in the ChiWIS inlet (a total of 12.6 minutes; see Fig.\ \ref{fig:timeseries} and Fig.\ \ref{fig:supp_iwc}). The resulting in-cloud sample is 4.25 hours total.
These cloud encounters ranged from a few seconds to a sustained 18.9 minutes during F8; there are 64 encounters lasting 1 minute or more.
For the final quantitative instrument comparison, we make one additional cut: we omit all data from three flights where cloud encounters were clearly far from saturation (F2, F4, F15). Two encounters were very short ($<$ 1 minute) and subsaturated: on F4, the aircraft descended through a small convective outflow at 11.7 km mixing with its environment, and on F15, it passed briefly through sublimating ice crystals at 17 km. In the third case, F2, the aircraft flew a flight plan designed to sample recent convective outflow at 14 -- 15 km; this encounter was on average $\sim$20 \% supersaturated in both instruments.
The final quantitative comparison sample then includes 9 Osan flights and 3.9 hours of cloud encounters, with a median estimated ice water content of $\sim$20 ppmv and a maximum $\sim$1000 ppmv (Fig.\ \ref{fig:supp_iwc}).

\noindent \textbf{2. Water vapor during ACCLIP: remote -- in situ, unpaired}

\textit{Data selection.} For MLS data, we use all retrievals within the time and spatial range of the ACCLIP South Korea deployment: 549 retrievals in August 2022 within a bounding box of latitude 20 -- 43 and longitude 123 -- 150, the approximate area spanned by the WB-57 flights. As recommended in \cite{livesey_version_2026}, we only use retrievals where the Status Flag is even, Convergence < 2, Quality > 0.7, and $\mathrm{H_2O}$ > 0.101 ppmv at pressures greater than 1 mb. For balloon data, we use all 11 launches out of Osan Air Base during this period, including all ascents and descents that have archived water vapor data.

\textit{Comparison.} We first create a single mean profile for each dataset. MLS v6 water vapor retrievals are provided on discrete pressure levels \citep{livesey_version_2026}. (In the UTLS, these are 178, 147, 121, 100, and 83 mb.) We transform into potential temperature ($\theta$) space using the MLS DMP product, provided for each retrieval but on a different pressure grid; we linearly interpolate onto standard MLS pressures. We then construct a UTLS profile by taking all MLS water vapor at 362 K $< \theta < 512$ K and averaging into four $\theta$ bins with midpoints at 373, 390, 414, and 445 K.
For aircraft and balloon data, we combine all OSAN measurements into a single mean profile for each instrument by binning in 3 K $\theta$ potential temperature bins.
We show these mean profiles in Fig. \ref{fig:mls}. To compare quantitatively to MLS, we coarsen all profiles onto the four MLS levels in our altitude range of interest, and compute the percentage difference with each instrument at each level.

\noindent \textbf{3. Water and its isotopic composition, cross-campaign: unpaired}

\textit{Data selection.} Because HWI had better performance in the second year of DCOTSS, we also show unpaired data from summer 2022, when both payloads were flown over the continental U.S. While the flights overlap in neither space nor time, they all cover regions affected by the North American monsoon, and the stratospheric values of water vapor and isotopologues around Salina, KS, and Houston, TX, are likely comparable. We use all 2022 flights out of Salina, KS, for which HWI archived final data at the relevant altitudes, 9 out of 11 flights from 26 May to 29 June. (See Table \ref{tab:campaign_dates} for details on all 15 DCOTSS science flights, including those out of Palmdale, CA.) To obtain a comparable volume of ACCLIP data, we use all 6 flights out of Houston, TX from 2021 and 2022: 3 HOU21 test flights (6 -- 17 August) and 3 HOU22 test and science flights (7 -- 14 July).

\textit{Comparison.}
This comparison exercise is complicated by the fact that DCOTSS focused on convective plumes, while the ACCLIP test flights were far from convection and cloud-free (though some show imprints of past convection). DCOTSS profiles below 420 K are therefore dominated by extremely wet, convectively influenced air that should carry a different isotopic signature. Many plumes also had anvil cirrus that would invalidate a comparison between total water and vapor, but the campaign provided no flag to distinguish cloudy and cloud-free air. To address both issues, we make quantitative comparisons only at altitudes above which clouds are unlikely to form ($\theta >$ 420 K) and below the altitude limit of the WB-57 ($\theta <$ 450 K). We construct mean profiles for each flight by binning in 2 K potential temperature bins.

\section{Results}
\subsection{Water vapor during ACCLIP: ChiWIS -- DLH, in situ, paired} \label{sec:dlh_chi}

\begin{figure}[h!t]
  \centering
  \includegraphics[width=1\linewidth]{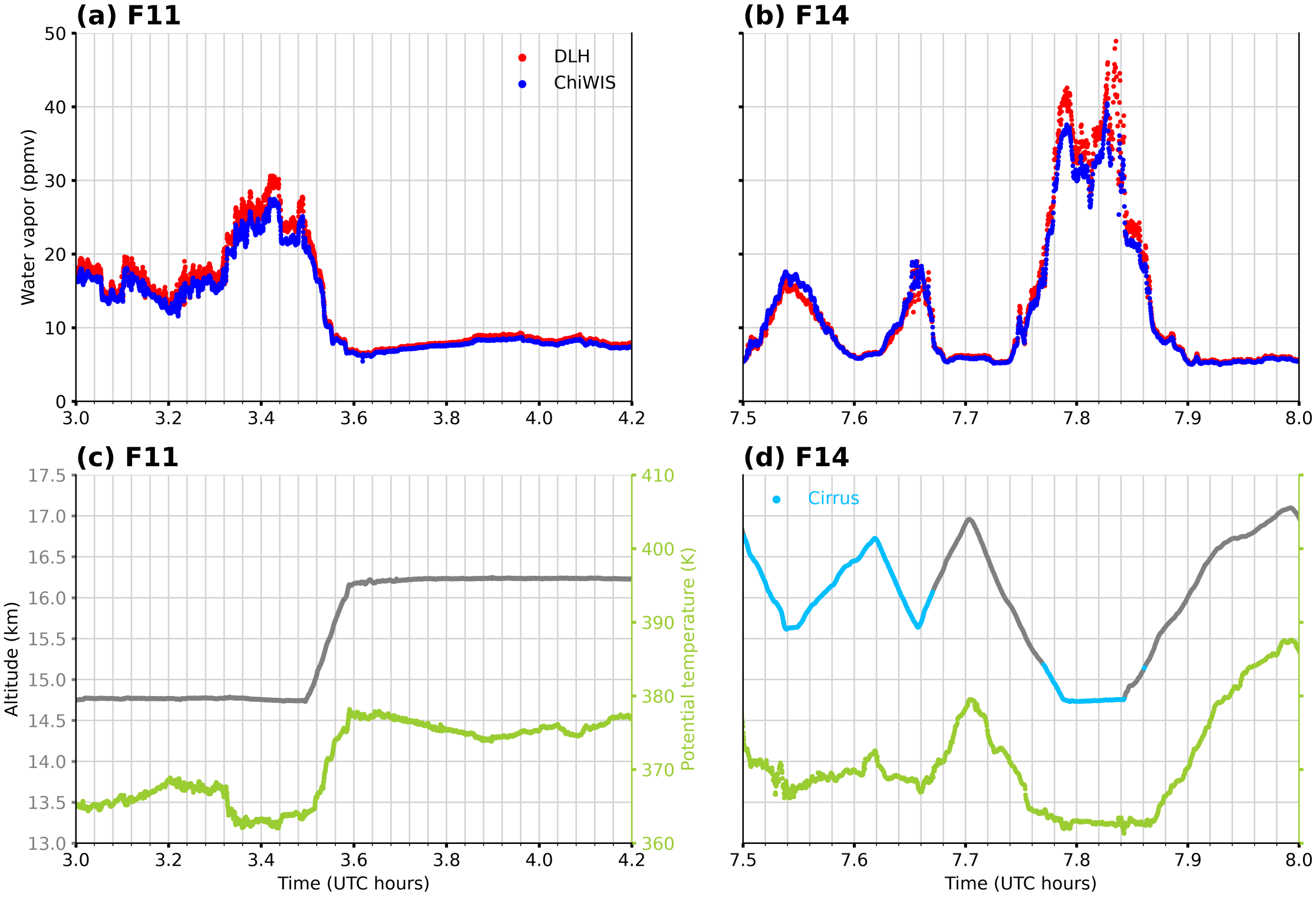} \caption[Example timeseries for portions of two WB-57 flights, comparing ChiWIS (blue) and DLH (red) 1s water vapor data]{Example timeseries for portions of two WB-57 flights, comparing ChiWIS (blue) and DLH (red) water vapor, both with 1s data, chosen to illustrate instrument behavior. \textbf{a), c)} F11 on 25 August 2022, a clear-sky flight that includes a tropospheric level leg with very large, fine-scale water vapor variations, then a stratospheric level leg with more constant water vapor. Both instruments track features well; see Figure \ref{fig:supp_f11_trop} for detail. \textbf{b), d)} F14 on 31 August 2022, showing two of the three dives into the cloud shield of tropical cyclone Hinnamnor and a later dive into a spiral arm. Light blue denotes the presence of cloud. Condensate during the dive at 7.55 hours was equivalent to $\sim$1000 ppmv vapor (Fig.\ \ref{fig:supp_iwc}) and ChiWIS appears briefly affected by sublimating ice particles in the inlet, but there is no sign of post-encounter contamination. Both panels show an offset at lower altitudes; see Figure 3 for explanation.
  } \label{fig:timeseries}
\end{figure}

The two in situ water vapor instruments carried on the WB-57, DLH and ChiWIS, show good precision and agreement. The two instruments agree closely, with a mean difference of 0.5 \% $\pm$ 3.5 \% in the UTLS ($\theta > 350$K) across the 16 ACCLIP HOU22 and OSAN flights considered here. These values exceed reported accuracies for each instrument.
We identify several underlying systematic issues, some of which have partially canceling effects; these are discussed below. Realized instrument precisions are broadly similar to reported laboratory values. Both instruments track fine-scale fluctuations in water vapor during flights, though DLH has a faster response time. Both match in clear and cloudy air. These results are demonstrated in Figure \ref{fig:timeseries}, which shows two example timeseries, one from a stepped UTLS flight in clear air and the other a series of dives into the cloud shield of tropical cyclone Hinnamnor. The following subsections provide more details on instrument precision, cloud effects, residual systematic effects, and benchmarking of measurements.

\textit{Precision and standard deviation.} The instruments show good apparent precision during ACCLIP. We estimate realized 1s precisions of 23 and 39 ppbv for ChiWIS and DLH, respectively, using a stratospheric flight segment where water vapor is fairly constant (a 3-minute level leg at 17.7 km during OSAN F2 with H$_2$O $\sim$5.3 ppmv; see Figure \ref{fig:f2_prec}). DLH estimated precision is slightly better than its literature value of Table \ref{tab:intruments_reported}. For the more sensitive ChiWIS, the estimated precision is 3$\times$ its implied literature value but likely includes real atmospheric variation, since it is dominated by oscillations in sync with the $\sim$0.2 m altitude instability produced by the aircraft's autopilot (Fig.\ \ref{fig:f2_prec}).
In this typical stratospheric leg, these estimated precisions are equivalent to $\sim$0.4 \% (ChiWIS) and 0.7 \% (DLH).
We would therefore expect a standard deviation of instrument differences of $\sim$0.8 \% from precision alone (adding in quadrature). Actual realized cross-instrument $\sigma$ during the campaign is 2--3 \% in the overworld stratosphere and 4--6 \% in the entire UTLS (Table \ref{tab:alts_differences}). The larger whole-UTLS value reflects an altitude-dependent systematic (discussed below), as well as some residual timing issues during dives and the integrating effect of the ChiWIS cell.
 The upper troposphere shows structure in water and other atmospheric tracers down to the finest timescales measured; these fine-scale fluctuations are readily captured by the open-path DLH but are somewhat smoothed by ChiWIS in 1s data. (See Figure \ref{fig:supp_f11_trop}, which shows details in the tropospheric section of Fig.\ \ref{fig:timeseries}, left).

\begin{table}[h!]

    \begin{tabular}{|| c | c | c ||}
    \hline
     & \multicolumn{2}{c||}{Difference ($\sigma$), both in \% } \\ \hline
     Campaign segment & Strat & UTLS \\
     & $>$ 380 K & $>$ 350 K \\ \hline
     HOU22 &  \textbf{1.6} (2.8)& \textbf{1.0} (3.6) \\ \hline
     OSAN 1 &  \textbf{1.8} (3.3) & \textbf{0.3} (6.1)  \\ \hline
     OSAN 2 &   \textbf{-2.5} (2.4) & \textbf{-3.8} (3.9) \\ \hline

\end{tabular}
\vspace{10pt}
\caption[Differences in paired ChiWIS and DLH water vapor measurements in ACCLIP 2022]{Differences in paired ChiWIS and DLH water vapor measurements in ACCLIP 2022, showing the mean (bold) and its standard deviation (plaintext) for different campaign segments. Negative means DLH is wetter.
Mean differences are less than 2 \%  before the shift in the last week. Combining all three campaign segments reduces mean UTLS differences to 0.5 \% $\pm$ 3.5.
In the stratosphere, the $\sigma \sim2-3 \%$ is about 3$\times$ the joint realized precision of both instruments. (See Table \ref{tab:intruments_reported}.) Over the whole UTLS, $\sigma$ is larger, $ \sim4-6 \%$, mostly due to an altitude-dependent systematic, not to temporal variations.
}
\label{tab:alts_differences}
\end{table}

\textit{Cloud encounters.} Clouds do not affect instrument differences in any but the most extreme encounters. While the open-path DLH is mostly insensitive to condensate, ChiWIS can potentially be affected by cloud particles sublimating in its heated inlet.
The instrument sublimates ice only in a few extreme cases like the first two dives into the cloud shield of Category 5 tropical cyclone Hinnamnor. Those dives saw the thickest near-tropopause clouds sampled in ACCLIP, with condensed-phase water equivalent to $\sim$1000 ppmv vapor (Fig.\ \ref{fig:supp_iwc}). The second of these dives is shown in Figure \ref{fig:timeseries}, right panel; for a few minutes during ascent ChiWIS is clearly enhanced by sublimating ice.
There is no evidence of residual contamination from adsorbed water after this or any cloud encounters during ACCLIP: instrument differences show no significant change going from clear air to cloudy or vice versa (Fig.\ \ref{fig:supp_after_cloud_encounters}).

\textit{Relative performance shift.} The strong agreement between ChiWIS and DLH during ACCLIP is complicated by a notable shift in relative performance in the last week of the campaign, when biases changed sign. This shift motivates our separation of OSAN1 and OSAN2. In the overworld stratosphere ($\theta > 380$ K), mean instrument differences in water vapor before the last week are 1.6 \% for HOU22 and 1.8 \% for OSAN1. In OSAN2, the last 5 flights of the campaign, they are -2.5 \%. When the entire UTLS is considered ($\theta > 350$ K), mean differences become more negative by 1--2 \% (Table \ref{tab:alts_differences}), implying that some part of instrument systematics is altitude dependent, but the OSAN1 to OSAN2 shift occurs at all altitudes. It and appears to be an absolute offset of about -180 ppbv (DLH wetter or ChiWIS drier). We estimate the shift using data at $\theta >$ 420 K, where mean differences go from 50 ppbv in OSAN1 to -130 ppbv in OSAN2. The shift is outside the joint precision of the instruments and clearly discernible. It is not correlated with any particular event or change of settings in either instrument (the ChiWIS cell opening to lab air incident is mismatched with this shift).

\begin{figure}[ht!]
  \centering
  \includegraphics[width=.8\linewidth]{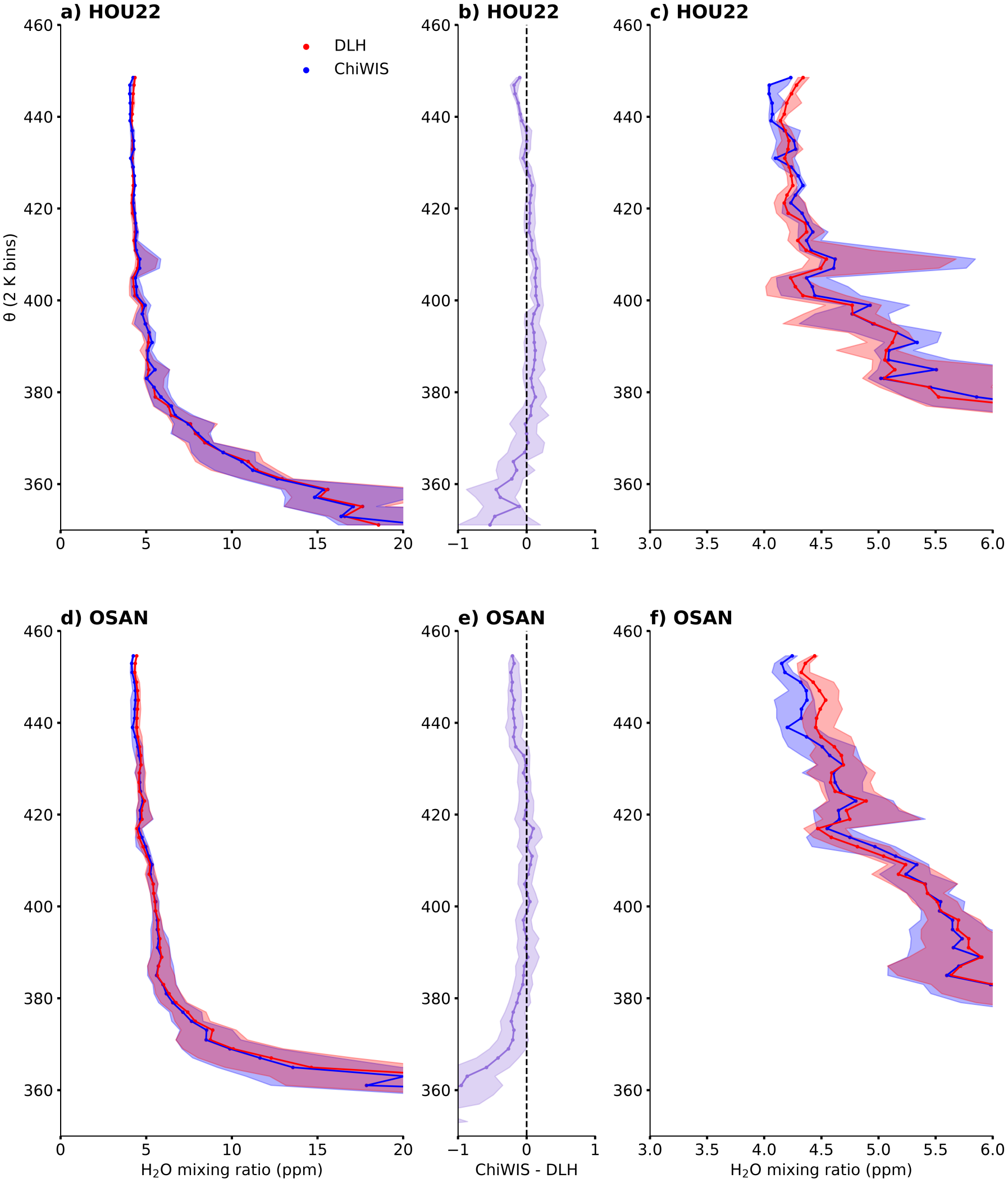} \caption[Comparison of paired water vapor measurements from ChiWIS (blue) and DLH (red) during ACCLIP, binned by potential temperature]{Comparison of paired water vapor measurements from ChiWIS (blue) and DLH (red) during ACCLIP, binned by potential temperature. Top row shows HOU22 and bottom OSAN. Solid lines show mean profiles calculated in 2 K potential temperature bins; shading represents the 25th and 75th percentiles. Most of this spread is real environmental variation. Left \textbf{(a, d)} and right \textbf{(c, f)} columns show measured water vapor, with the right zoomed in to highlight the dry stratosphere. The middle column \textbf{(b, e)} shows absolute differences in ppmv, as ChiWIS - DLH. DLH is wetter at the highest and lowest UTLS altitudes.
  These altitude-dependent systematics are robust throughout ACCLIP.
  } \label{fig:cd-and-zoom}
\end{figure}

\begin{figure}[ht!]
  \centering
  \includegraphics[width=.7\linewidth]{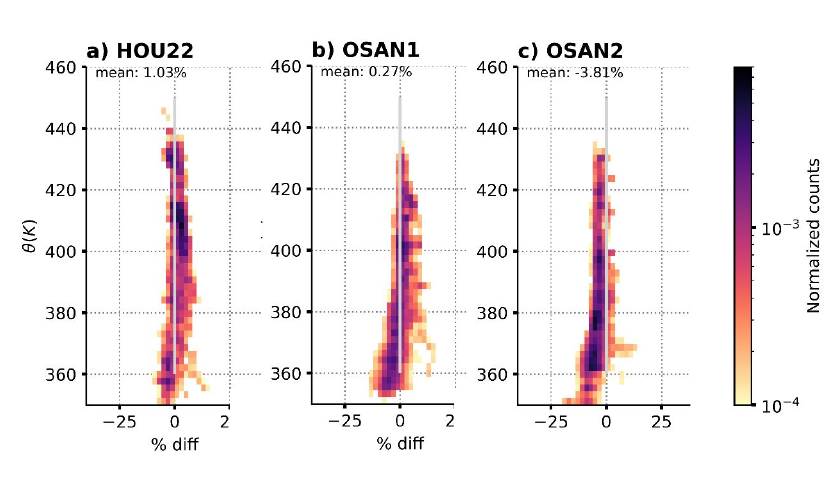}\label{fig:per_diff_pot_science}
  \caption[Bias as a function of sampling: normalized heatmaps of percent difference between ChiWIS and DLH]{Bias as a function of sampling: normalized heatmaps of percent difference between ChiWIS and DLH as a function of potential temperature for \textbf{a)} HOU22, \textbf{b)} OSAN1, and \textbf{c)} OSAN2. The gray line highlights zero.  Numbers at the top left corner in each panel show the mean percent difference for that campaign segment, for $\theta$ > 350 K.  HOU22 involved more time in the stratosphere than did OSAN1 and OSAN2. See Fig.\ \ref{fig:supp_per_diff_pot_temp_per_flight} for individual HOU22 and OSAN flights.}
  \label{fig:heatmaps}
\end{figure}

\textit{Altitude-dependent systematics.} During ACCLIP, altitude-dependent instrument differences were small but robust across campaign segments (Fig.\ \ref{fig:cd-and-zoom}, which groups all of OSAN).
DLH measured wetter than ChiWIS both at the highest flight altitudes and lower down in the upper troposphere.
This artifact cannot be the result of environmental contamination, which should not affect DLH and would act in the opposite direction for ChiWIS. The effect appears temperature-dependent at high altitudes and either temperature- or pressure-dependent in the troposphere; in neither region is it a simple function of concentration (Fig.\ \ref{fig:supp_diag_low_high}). We therefore also rule out optical contamination in ChiWIS, which would produce a concentration-dependent artifact.
While attribution is difficult, temperature- and pressure-dependent effects are more common in open-path instruments that require modeling instrument response over a wide range of atmospheric conditions.
The presence of altitude-dependent systematics means that instrument agreement will depend on the aircraft flight profile. ChiWIS and DLH agreed better in HOU22 in part because the Houston flights spent more time in the stratosphere, where agreement is best: see Figure \ref{fig:heatmaps}, which shows heatmaps of instrument differences in altitude space. (See Figure \ref{fig:supp_per_diff_pot_temp_per_flight} for similar heatmaps for individual flights, which also show the timing of the shift in instrument performance between F10 and F11.)

\begin{figure}[h]
  \centering
  \includegraphics[width=.7\textwidth]{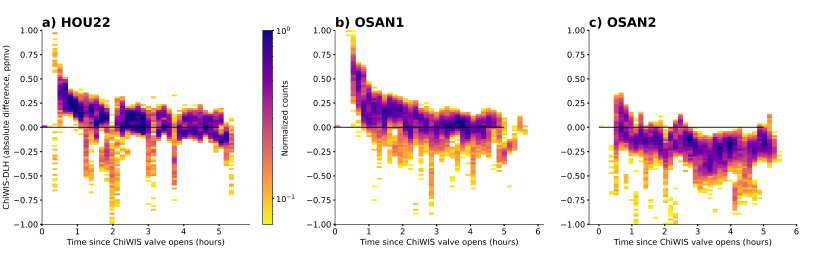}
  \caption[Bias as a function of time between ChiWIS and DLH]{Bias as a function of time: normalized heatmaps of the absolute difference between ChiWIS and DLH as a function of flight time, for \textbf{a)} HOU22, \textbf{b)} OSAN1, and \textbf{c)} OSAN2. For each flight, 0 is the time of the first ChiWIS archived data, when instrument valves open; the initial minutes are off-scale. ChiWIS is initially wetter than DLH, likely due to adsorbed water vapor in the unsealed inlet tubing. The contamination trends down (median $\tau = 50$ minutes from exponential fits)
  and converges in $\sim$ 1.5 hours. After 1.5 hours, the mean offset above $\theta$ = 420 K between ChiWIS and DLH is -0.00, 0.05, and -0.13 ppmv for HOU22, OSAN1, and OSAN2 (the values do not change if restricting to after 1.5 hours), respectively. Other large excursions are likely the result of residual timing differences between ChiWIS and DLH, which can produce artifacts on individual dives.}
  \label{fig:drying_out}
\end{figure}

\textit{Time-dependent systematics.} One additional issue affects ChiWIS: a small contamination after valves first open, which decays away over the first two hours of the flight (Fig.\ \ref{fig:drying_out}). This effect occurs even though the instrument has hydrophobic coatings and is flushed before each flight with ultra-zero air, since the aircraft sits on the runway for several hours before take-off without an airtight cover on the inlet tube. When the ChiWIS valves open, wet air from the unsealed inlet is pulled into the optical cell; some of that water is adsorbed on surfaces and produces a lingering effect that drops approximately exponentially.
By an hour into the flight, the effect is $\sim$0.1 ppm. The effect is highly consistent across all flights in ACCLIP 2022 (Fig.\ \ref{fig:supp_drying_each_flight}).
While this is an area for improvement, note that the effect
is small relative to instrument discrepancies in past campaigns and can be readily diagnosed because of the consistent performance of both instruments.

\begin{figure}[h!]
\centering
\includegraphics[width=1\linewidth]{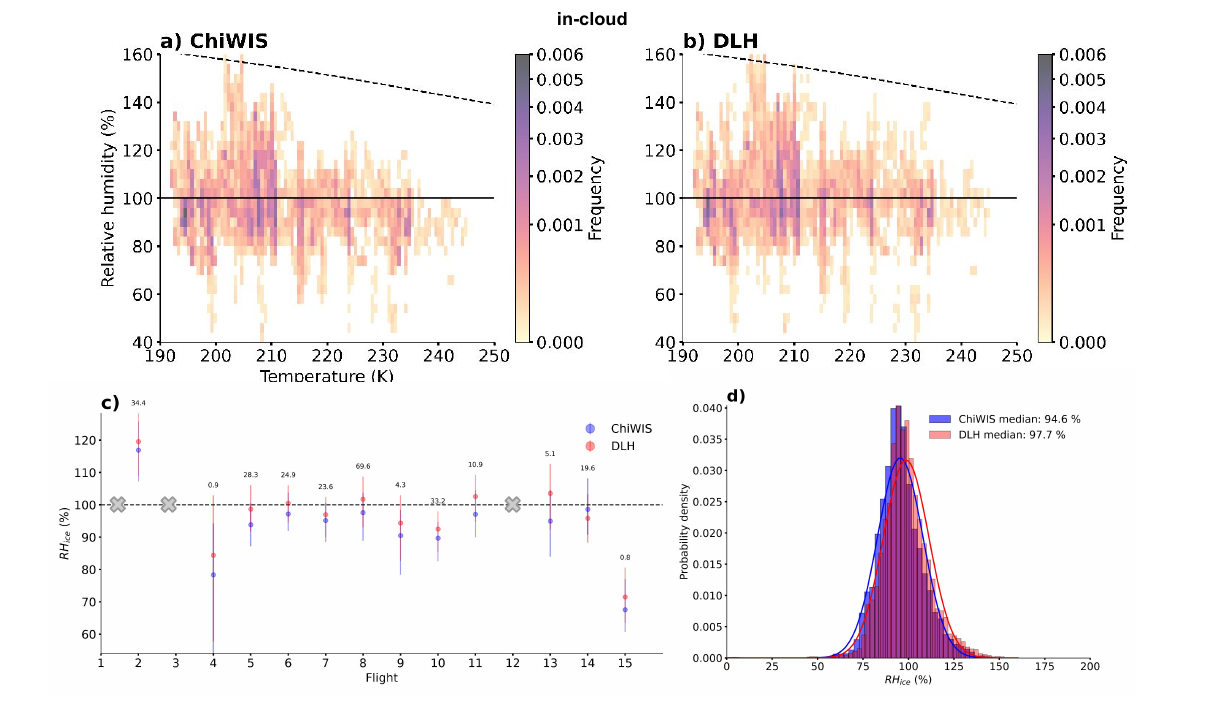}
\caption[UTLS cloud encounters during ACCLIP]{
UTLS cloud encounters during ACCLIP OSAN. \textbf{a, b)}: Relative humidity with respect to ice for ChiWIS and DLH, respectively, for all cloud encounters in the UTLS ($\theta$ > 350 K) besides ascents and the F14 inhalation period, a total of 4.25 hours. The solid line denotes 100\% RH$_{ice}$, and the dashed line the homogeneous nucleation threshold from \cite{koop_water_2000}. \textbf{c)} Cloud encounters by flight day, for all 12 OSAN flights with UTLS cloud encounters. Dots and lines show the RH$_{ice}$ mean and IQR (25th-75th percentile);
numbers denote minutes spent in-cloud. F1 and F3 have missing data, and F12 saw clouds only at low altitude. For benchmarking, we omit the 3 flights whose encounters were far from saturation: F2, F4, and F15.  \textbf{d)} Distribution of ChiWIS (blue) and DLH (red) in-cloud RH$_{ice}$ for the 9 benchmarking flights, a total of 3.9 hours. Solid lines are Gaussian fits, and
numbers in the legend are true medians (94.6\% and 97.7\% for ChiWIS and DLH). The distributions are similar for both instruments, with IQRs of 14.8 and 14.2\% for ChiWIS and DLH. Both distributions are physically plausible.
} \label{fig:cd_rh_cloud}
\end{figure}

\textit{Benchmarking.} To provide a check on absolute accuracy during flight, we use measurements of water vapor within clouds, where we expect relative humidity over ice to be centered around 100\% (for T$> 205$K) and to never exceed saturation over liquid water. Both instruments produce physically reasonable results on the standard diagnostic plot of in-cloud RH$_{\textrm{ice}}$ against temperature  (Fig.\ \ref{fig:cd_rh_cloud}, which shows all 3.9 hours of OSAN UTLS cloud encounters; see Section \ref{sec:methods}). Using our more restricted quantitative benchmarking dataset (omitting flights F2, F4, and F15, where cloud encounters were not saturated), the distribution of RH$_{\textrm{ice}}$ for each instrument is nearly Gaussian but slightly right-skewed (Fig.\ \ref{fig:cd_rh_cloud}d). Median in-cloud RH$_{\textrm{ice}}$ is 97.7\% for DLH and 94.6\% for ChiWIS, with both means $\sim$1\% higher.
While DLH is closer to saturation, both values are physically plausible. Their -2.6\% difference is as expected for the locations of cloud encounters, i.e.\ it is predictable from the altitude-dependent systematic of Figure 3. This exercise cannot definitively identify which instrument shifted performance in the last week. From OSAN1 to OSAN2, in-cloud RH$_{\textrm{ice}}$ increases by 3.6\% for ChiWIS and 5.2\% for DLH if we exclude F14, the Hinnamnor flight when ChiWIS saw sublimation of ice particles.
Both instruments show similar spread in in-cloud RH$_{\textrm{ice}}$, suggesting the variations are real: 25th-75th interquartile ranges are 14.2\% for DLH and 14.8\% for ChiWIS.

\clearpage
\subsection{Water vapor during ACCLIP: remote – in situ, unpaired} \label{sec:satellite}
\vspace{-0.2cm}

\begin{figure}[h!]
  \centering
  \includegraphics[width=.4\linewidth]{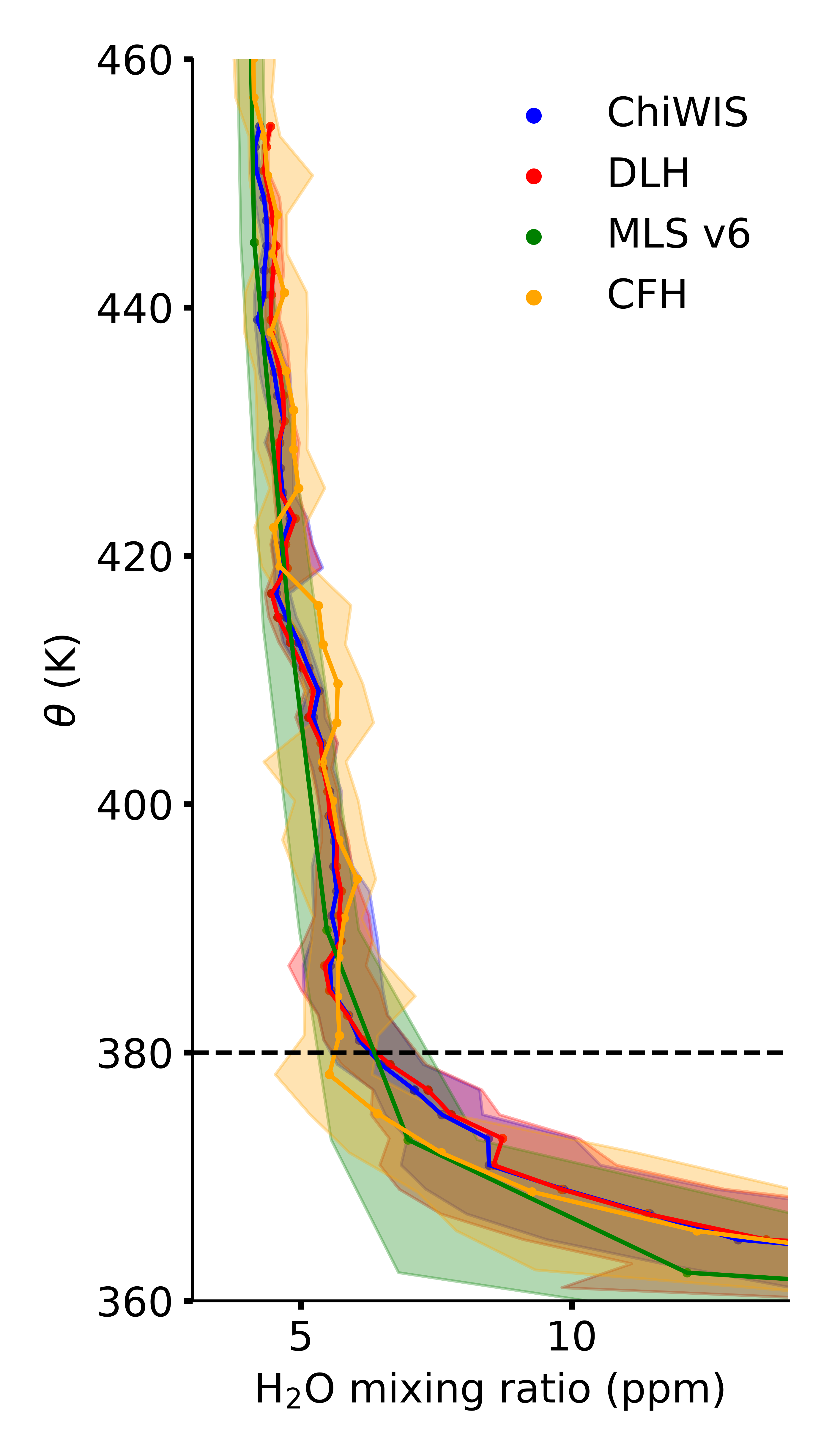}
\caption[Comparison of MLS, ChiWIS, DLH, and CFH]{Comparison of water vapor from MLS (green), in situ aircraft instruments (ChiWIS -- blue and DLH -- red), and a balloon-borne frostpoint hygrometer (orange), at the resolution of their respective constructed mean profiles. The dashed black line shows the approximate cold point tropopause (17 km). Shaded regions mark the interquartile range of all data from each instrument binned by potential temperature. See Sect. \ref{sec:methods} for details.
  Between 400 and 420 K, CFH measurements tend to be wetter but still agree with aircraft instruments (within the 95 \% confidence interval).
  }
  \label{fig:mls}
\end{figure}

The aircraft instruments also agree with local balloon frostpoint soundings (CFH) and with satellite-borne MLS (Microwave Limb Sounder) v6 retrievals.
To compare non-colocated measurements, we construct a mean profile for each instrument (Fig.\ \ref{fig:mls}), then coarsen it to the four UTLS MLS potential temperature bins, as described in Sect. \ref{sec:methods}. Table \ref{tab:mls_compare} shows mean values and 95\% confidence intervals for each instrument at the four levels. Aircraft and balloon instruments are consistent at all altitudes, though CFH shows large and likely unphysical variability both within and between flights (Fig.\ \ref{fig:supp_balloon}). The balloon soundings include values seen by no other instrument, especially at 380 K where values on multiple days are as low as $\sim$2 ppm; no ACCLIP aircraft measurement is ever drier than 3.5 ppm. MLS retrievals are substantially drier in the tropospheric level ($\theta$ = 373 K), but this likely reflects sampling rather than instrument issues: aircraft flights targeted recent convection, i.e.\ anomalously wet air, while MLS retrievals fail in the thickest clouds \citep{liang_record_2011}. In the stratosphere, MLS is highly stable and 0.2--0.3 ppmv drier than the in situ instruments but consistent with them for all cases other than DLH at the highest level ($\theta$ = 445 K).
The agreement between aircraft instruments and MLS v6 during ACCLIP is similar to that found by \cite{singer_intercomparison_2022} during StratoClim using MLS v4. In that comparison, v5 appeared too dry; \cite{livesey_version_2026} confirm that of the different MLS retrieval versions, v5 is anomalously dry in the UTLS.

\begin{table}[hb]
\begin{tabular}{|| c | c | c | c |c ||}
    \hline
     & \multicolumn{4}{c||}{Mean [95\% CI] - in ppm} \\ \hline
     Instrument & \multicolumn{4}{c||}{Bin midpoint, K} \\ \hline
     & 373 &  390 & 414 &  445\\ \hline
     MLS & \textbf{6.7} [6.5, 6.8] & \textbf{5.5} [5.5, 5.6] & \textbf{4.8} [4.8, 4.9] & \textbf{4.2} [4.1, 4.2] \\ \hline
     ChiWIS &  \textbf{8.9} [7.4, 10.4]& \textbf{5.9} [5.5, 6.3] & \textbf{5.1} [4.8, 5.4] & \textbf{4.4} [4.2, 4.5] \\ \hline
     DLH &  \textbf{8.9} [7.4, 10.4]& \textbf{5.8} [5.5, 6.2] & \textbf{5.1} [4.8, 5.5] & \textbf{4.5} [4.4, 4.6] \\ \hline
     CFH & \textbf{7.9} [5.9, 10.0]& \textbf{6.0} [5.3, 6.8] & \textbf{5.4} [4.8, 6.0] & \textbf{4.4} [4.0, 4.8] \\ \hline
\end{tabular}
\vspace{10pt}
\caption[Unpaired ACCLIP water vapor instrument comparison for the four UTLS MLS $\theta$ levels]{Unpaired ACCLIP water vapor instrument comparison for the four UTLS MLS $\theta$ levels: mean mixing ratio values (bold) and 95\% confidence intervals (plaintext, brackets), constructed using the Student $t$ test, for aircraft (ChiWIS, DLH), balloon (CFH), and satellite (MLS) instruments. In situ instruments are consistent at all levels, though CFH shows high variability. MLS is significantly drier at the lowest $\theta$ level, likely because of sampling differences rather than measurement error.
}
\label{tab:mls_compare}
\end{table}

\clearpage

\subsection{Water and its isotopic composition, cross-campaign: unpaired}

We attempt an unpaired comparison using DCOTSS measurements taken in 2022. During summer 2022, both campaigns sampled the North American Monsoon, but at different times and with very different flight plans and resulting sampling.
ACCLIP flights out of Houston, TX, sampled clear air nearly free of convective influence, while
DCOTSS flights out of Salina, KS, targeted wet convective plumes, many with detrained ice particles. Convective remnants dominated lower altitudes and were seen up to 463 K $\theta$ (Table 4 of \cite{bowman_dynamics_2026} and Table 1 of \cite{homeyer_extreme_2023}). These sampling differences make comparing profiles complicated.

\begin{figure}[!ht]
\centering
\includegraphics[width=.75\linewidth]{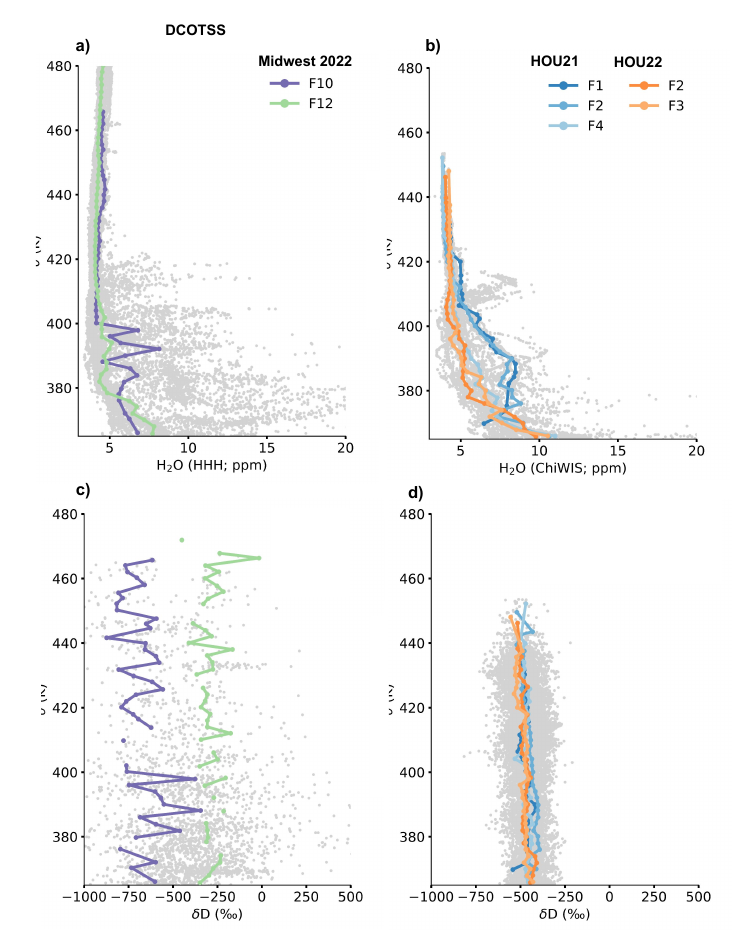}
\caption[Water and water isotopes from DCOTSS and ACCLIP campaigns]{\textbf{a)} DCOTSS 2022 HHH water vapor (grey), with colored profiles binned profiles (2 K bins) showing flights that report water isotopologues at high potential temperature. \textbf{b)} ACCLIP 2021 and 2022 ChiWIS water vapor measurements (grey), colored profiles are binned by potential temperature (2 K bins) \textbf{c)} DCOTSS 2022 HWI total water isotopologue measurements (grey - all measurements, colored lines - binned profiles) \textbf{f)} ChiWIS water vapor isotopologue measurements (grey - all measurements, colored lines - binned profiles).} \label{fig:isotope}
\end{figure}

We therefore focus our comparison on those flights least affected by convective activity. Figure \ref{fig:isotope} shows measurements from the North American Monsoon region (9 DCOTSS and 6 ACCLP flights, as described in Sect. \ref{sec:methods}) and highlights mean profiles on selected flight days we designate as non-convective: 2 each for DCOTSS and ACCLIP in 2022, plus the 3 ACCLIP test flights in 2021. Both the DCOTSS flights (F10 and F12) have low relative humidity,
so that HWI measures water vapor only. Although the goal is to compare water isotopologue measurements from HWI and ChiWIS, we first use the higher-precision HHH water vapor to validate the sampling. Water vapor values on those flights converge reasonably well in the stratosphere (Fig.\ \ref{fig:isotope}a,b). Because the DCOTSS ER-2 aircraft flew to higher altitudes, we restrict the comparison to a region well-covered by both campaigns (420 K < $\theta$ < 450 K) and find that water vapor measurements there show low variability and agree to within 1 $\sigma =$ standard deviation: HHH measured 4.4 with $\sigma =$ 0.3 ppmv in 2022 and ChiWIS measured 4.2 ppmv in both years, with $\sigma =$ 0.3 ppmv in 2021 and 0.2 ppmv in 2022. These flights are therefore appropriate for a cross-campaign comparison of water isotope measurements.

Water vapor mixing ratios show variation in the troposphere but stay relatively constant in the stratosphere.
While HHH stratospheric water vapor was quite consistent during DCOTSS, the HWI water vapor isotopologue measurements show large
variations between flights (Fig.\ \ref{fig:isotope}c). On the two highlighted DCOTSS flight days (F10 and F12, 5 days apart), the mean UTLS water vapor $\mathrm{\updelta D}$ measured by HWI differs by  $\sim$ 350 $\permil$. The shift is nearly identical in both the upper troposphere and lower stratosphere. For the 420 -- 450 K $\theta$ region,
the HWI mean and 95\% confidence interval is $\mathrm{-662 \pm 38 \permil}$ for F10 (n = 91) and $\mathrm{-310 \pm 32 \permil}$ for F12 (n = 21). Although the number of data points is limited (reported 10 s HWI measurements have dropouts, especially at high altitude, and on F12 stop after 2.5 hours), the difference is significant and nearly outside the envelope of measurements on each day. From the above information, we conclude that the HWI shift is instrumental.
ChiWIS $\mathrm{\updelta D}$ mean stratospheric measurements are relatively constant, as expected, differing by a few tens of per mil at most across flights (Fig.\ \ref{fig:isotope}d). On the two highlighted ACCLIP HOU22 flights (F2 and F3, 2 days apart), ChiWIS mean and 95\% confidence interval in the 420--450 K $\theta$ region is -499 $\pm$ 5.3\textperthousand \ for F2 (n = 846) and -521 $\pm$ 4\textperthousand \ for F3 (n = 698). ChiWIS measurements are also similar across years, with 2021 and 2022 mean $\mathrm{\updelta D}$ values in the same $\theta$ region differing by just 34$\permil$. For the highlighted ACCLIP flights, ChiWIS stratospheric mean and 95\% confidence interval is $\mathrm{-475 \pm 2.3 \permil}$ in 2021 and $\mathrm{-509 \pm 2.6 \permil}$ in 2022 (2021: 3 flights, n=2722, and 2022: 2 flights, n=1544). From the ChiWIS data, we see that water vapor isotopic composition has strong day-to-day variability in the convective troposphere, but the stratosphere changes little. (See Figures \ref{fig:supp_chi_dd} and \ref{fig:supp_hwi_dcotss_2022} for individual $\delta$D profiles for each ACCLIP and 2022 DCOTSS flight in our sample.)

Although a meaningful comparison for $\delta$ D is difficult, we can examine time-dependent responses for each instrument separately. For ChiWIS, the effects of inlet contamination are visible for the first half-hour of each flight, with anomalously heavy water vapor, but measurements stabilize afterwards (Fig.\ \ref{fig:supp_chi_dd_contam}). (We recommend that science users exclude these first 30 minutes of data.) The response is similar in both years, even though water vapor contamination was more severe in 2021. In the 2021 vs.\ 2022 mean ChiWIS stratospheric $\mathrm{\updelta D}$, all data points used lie outside the first hour of flight, but residual contamination may contribute slightly to the 34$\permil$ difference. For HWI, identifying contamination artifacts is complicated by the data gaps. From the data available, we cannot identify any time-dependent trends (Fig.\ \ref{fig:supp_flight_alts_dd_dcotss}).

\section{Summary and Discussion}

This intercomparison exercise shows that
agreement between in situ water vapor instruments in the UTLS can be very good. The mean paired difference and standard deviation between ChiWIS and DLH during the entire ACCLIP 2022 campaign is 0.5 \% and 3.5 \%, similar to the -0.4 \% and 6.8 \% found by \cite{singer_intercomparison_2022} between ChiWIS and FLASH during StratoClim. We find consistency across multiple measurement techniques. The StratoClim and ACCLIP campaigns together included both laser absorption spectrometers and Ly-$\alpha$ photofragment fluorescence hygrometers, both closed-cell and open-path instruments, and both multipass and cavity-enhanced spectrometers. The in situ measurements on both campaigns were consistent with satellite MLS retrievals and reasonably so with a balloon-borne frost-point hygrometer. Despite a long history of instrument disagreements, there appears to be no intrinsic barrier to accurate, science-quality UTLS water vapor measurements.

Despite the agreement in this intercomparison, instrument improvements are still possible. We identify three small but significant systematic effects in one or both of ChiWIS and DLH, some with opposing effects that cancel. These are: 1) a robust altitude-dependent bias that makes DLH a few percent wetter than ChiWIS in the upper troposphere and at maximum flight altitude; 2) contamination after ChiWIS valves open that makes ChiWIS wetter; and 3) an unexplained shift in relative instrument performance in the last week of the campaign that appears to be a $\sim$0.18 ppmv offset.
For 1), the altitude-dependent effect appears related to temperature and possibly also pressure; if it is an issue with the open-path DLH, it may be retroactively fixable with improved spectroscopic parameters. Note that there is no altitude dependence in the comparison of ChiWIS and FLASH in \cite{singer_intercomparison_2022}. For 2), ChiWIS contamination is reduced by pre-flight flushing but remains significant. It could be further reduced by sealing the inlet pre-flight or exhausting the air in the cell through the inlet when the valves initially open. For 3), the abrupt 0.18 ppmv shift at the end of the campaign, it is not yet clear which instrument is responsible, but investigation is ongoing. In all cases, note that these small effects can be diagnosed only because DLH and ChiWIS perform so consistently.

The use of water isotopologues for understanding UTLS water transport and cloud microphysics is hampered by the lack of instruments to provide cross-validations.
The DCOTSS instrument is now decommissioned, and few other in situ instruments are capable of UTLS isotopic measurements. No existing satellite instrument can provide a definitive UTLS validation.
The ACE-FTS instrument, which provides the only current high-vertical-resolution water isotopologue retrievals in the UTLS \citep{sarkar_wiso-sat_2026}, shows systematic discrepancies with in situ measurements in this region, in part due to sampling but also likely to spectroscopic issues \citep{clouser_systematic_2026}. ChiWIS water isotopic measurements appear to be science-quality -- they are highly consistent in the stratosphere both flight-to-flight and between years -- but for any difficult measurement, cross-validation by independent methods is critical. Increasing measurement capacity for UTLS water vapor isotopologues should be a priority.

These results show the importance not only of measurement redundancy on aircraft campaigns but of effective communication and data-sharing between instrument teams. UTLS water vapor measurements are never trivial, and all instruments are subject to problems that are difficult to even detect, much less diagnose, in isolation. Paired water vapor instruments remain essential for aircraft payloads, ideally using different techniques, to leverage their different strengths. In ACCLIP, for example, ChiWIS is insensitive to external conditions; DLH is impervious to contamination and has a far faster data rate. The exercise here is intended as a model for the care and cooperation that lead to accurate measurements of this key component of the Earth's atmosphere.

\clearpage

\noappendix

\clearpage

\dataavailability{ACCLIP measurements: MMS temperatures, CAPS cloud presence, ChiWIS water vapor, and DLH data are available on the NASA LARC site (\url{https://www-air.larc.nasa.gov/}). DCOTSS HWI and HHH data can be found at NASA's Earthdata Search (\url{https://search.earthdata.nasa.gov/}). Balloon data (L. Kalnajs and M. Norgren) can be found at \url{https://data.eol.ucar.edu/}. MLS and MLS DMP data can be found at \url{https://disc.gsfc.nasa.gov/}.}

\authorcontribution{In situ measurements were provided by CK, AD, BC, and EM (ChiWIS); GD (DLH), and DS (HWI). The authors thank Apoorva Pandey (HWI) and Jessica Smith (HHH). CK performed the analysis, with input from BC and EM. CK prepared the manuscript, with input from BC and EM, and comments from all coauthors.}

\competinginterests{The authors declare no competing interests}

\disclaimer{}

\begin{acknowledgements}
\end{acknowledgements}

\bibliographystyle{copernicus}
\bibliography{Copernicus_LaTeX_Package/INTERCOMPARISON_PAPER, Copernicus_LaTeX_Package/new, Copernicus_LaTeX_Package/TYPHOOON_REAL_BIB3}

\clearpage
\beginsupplement

\vspace{0.5cm}
\begin{table}[ht]
\resizebox{0.98\textwidth}{!}{
\begin{tabular}
{||C{2cm}|C{10cm}|C{9cm}||}
 \hline
\textbf{Acronym} & \textbf{Name} & \textbf{Technique} \\
\hline
\textit{ACE-FTS} & Atmospheric Chemistry Experiment - Fourier Transform Spectrometer & solar occultation remote sensing \\
\hline
AIMS & Atmospheric Ionization Mass Spectrometer for water vapor & mass spectrometer \\
\hline
\textit{AIRS} & Atmospheric Infrared Sounder & nadir infrared and microwave remote sensing \\
\hline
ALBATROSS & -- & quantum-cascade laser absorption spectroscopy \\
\hline
ALIAS & Aircraft Laser Infrared Absorption Spectrometer & infrared tunable diode laser absorption \\
\hline
CFH & Cryogenic Frost point Hygrometer &  chilled mirror \\
\hline
ChiWIS & Chicago Water Isotope Spectrometer & tunable diode laser integrated cavity output spectroscopy,  2.7 $\mu$m\\
\hline
CIMS & Chemical Ionization Mass Spectrometer & chemical ionization mass spectroscopy \\
\hline
CMDL & NOAA / ESRL / GMD frost point hygrometer & chilled mirror \\
\hline
Cryo & Laboratoire de Météorologie Dynamique cryogenic frost point hygrometer & chilled mirror \\
\hline
DIAL & DIfferential Absorption Lidar& differential absorption lidar\\
\hline
DLH & Diode Laser Hygrometer & tunable diode laser absorption \\
\hline
FISH & Fast In situ Stratospheric Hygrometer& Lyman-$\upalpha$ fluorescence\\
\hline
FLASH & Fluorescent Advanced Stratospheric Hygrometer & Lyman-$\upalpha$ fluorescence\\
\hline
FLASH-B & Fluorescent
Lyman-$\upalpha$ Stratospheric Hygrometer for Balloons & Lyman-$\upalpha$ fluorescence \\
\hline
FPH & Frost Point Hygrometer & chilled mirror \\
\hline
HAI & Hygrometer for Atmospheric Investigations & tunable diode laser absorption \\
\hline
\textit{HALOE} &Halogen Occultation Experiment & solar occultation remote sensing \\
\hline
Hoxotope & -- & Lyman-$\upalpha$ fluorescence\\
\hline
HTW & Harvard Total Water hygrometer & Lyman-$\upalpha$ fluorescence\\
\hline
HWV & Harvard Water Vapor & Lyman-$\upalpha$ fluorescence\\
\hline
Harvard ICOS & Harvard Integrated Cavity Output Spectrometer & tunable diode laser integrated cavity output spectroscopy, 6.7 $\mu$m\\
\hline
HWI & Harvard Water Isotopes & tunable diode laser integrated cavity output spectroscopy, 2.7 $\mu$m\\
\hline
JLH & JPL (Jet Propulsion Laboratory) Laser Hygrometer & tunable diode laser absorption\\
\hline
LASE & Lidar Atmospheric Sensing Experiment & differential absorption lidar \\
\hline
\textit{MIPAS} & Michelson Interferometer for Passive Atmospheric Sounding & limb-viewing interferometry remote sensing \\
\hline
\textit{MLS} & Microwave Limb Sounder & limb microwave thermal emission remote sensing \\
\hline
Pico-Light & -- & tunable diode laser absorption spectroscopy \\
\hline
SAWfPHY & -- & surface acoustic wave frost point hygrometry \\
\hline
\textit{SCIAMACHY} & SCanning Imaging Absorption spectroMeter for Atmospheric CartograpHY & nadir and limb differential optical absorption spectroscopy \\
\hline
SHARC & Sophisticated Hygrometer for Atmospheric ResearCh & tunable diode laser absorption \\
\hline
Snow White & -- & chilled mirror \\
\hline
Vaisala RS92 & -- & chilled mirror\\
\hline
\end{tabular}
}
\vspace{.3cm}
\caption[Instruments used in the comparisons of Table \ref{tab:past_measurements}]{Instruments used in the comparisons of Table \ref{tab:past_measurements}, for those comparisons that reported conclusive results. Italics denote a remote sensing instrument; the rest are in situ. The last column provides a brief description of the measurement technique.}
\label{tab:inst_acronyms}
\end{table}

\begin{table}
\begin{itemize}
\item AFWEX: Atmospheric Radiation Measurement (ARM) –First International Satellite Cloud Climatology Project (ISCCP) Regional Experiment (FIRE) Water Vapor Experiment
    \item AquaVIT / 4: Aqua Validation and Intercomparison Experiment
    \item MACPEX: Midlatitude Airborne Cirrus Properties EXperiment
    \item ML-CIRRUS: Midlatitude CIRRUS
    \item POLARIS: NASA Photochemistry of Ozone Loss in the Arctic Region In Summer
    \item POLINAT / 2: Pollution from Aircraft Emissions in the North Atlantic Flight Corridor
    \item PreAVE: Preliminary Aura Validation Experiment
    \item SOLVE: Stratospheric Aerosol and Gas (SAGE) III Ozone Loss and Validation Experiment
    \item SONEX: Subsonic assessment of Ozone and Nitrogen oxide EXperiment
    \item S-RIP: SPARC Stratosphere troposphere Processes and their Role in Climate Reanalysis Intercomparison Project
    \item StratoClim: Stratospheric and upper tropospheric processes for better climate predictions
    \item TROCCINOX: Tropical Convection, Cirrus and Nitrogen Oxides
\end{itemize}
\caption[Aircraft campaigns involved in the comparisons of Table \ref{tab:past_measurements}]{Aircraft campaigns involved in the comparisons of Table \ref{tab:past_measurements}: acronyms and full names.}\label{tab:campaigns}
\end{table}

\begin{table}[ht!]
    \centering
    \resizebox{0.35\textwidth}{!}{
        \begin{tabular}{||c c c||}
            \hline
            Date & Flight number & Used for comparison exercise \# \\
            \hline

            \multicolumn{3}{||c||}{\textbf{ACCLIP HOU21}} \\
            \hline
            \textbf{6 Aug 2021}  & \textbf{1} & \textbf{3} \\
            \textbf{10 Aug 2021} & \textbf{2} & \textbf{3} \\
            \textit{14 Aug 2021} & \textit{3} & \textit{no ChiWIS data} \\
            \textbf{17 Aug 2021} & \textbf{4} & \textbf{3}  \\
            \hline

            \multicolumn{3}{||c||}{\textbf{ACCLIP HOU22}} \\
            \hline
            \textbf{4 July 2022} & \textbf{1} & \textbf{1, 2}, 3\\
            \textbf{16 July 2022} & \textbf{2} & \textbf{1, 2, 3}\\
            \textbf{18 July 2022} & \textbf{3} & \textbf{1, 2, 3} \\
            \hline

            \multicolumn{3}{||c||}{\textbf{DCOTSS 2022}} \\
            \hline
            \textit{13 May 2022} & \textit{test flight} & \textit{out of CA; no isotope data} \\
            {26 May 2022} & {1} & 3
            \\
            \textit{29 May 2022} & \textit{2} & \textit{no isotope data at high alts} \\
            {31 May 2022} & {3} & 3
            \\
            {2 June 2022} & {4} & 3
            \\
            {5 June 2022} & {5} & 3
            \\
            {8 June 2022} & {6} & 3
            \\
            {10 June 2022} & {7} & 3
            \\
            \textit{11 June 2022} & \textit{8} & \textit{no isotope data} \\
            \textit{21 June 2022} & \textit{9} & \textit{no isotope data} \\
            \textbf{24 June 2022} & \textbf{10} & \textbf{3} \\
            {27 June 2022} & {11} & 3
            \\
            \textbf{29 June 2022} & \textbf{12} & \textbf{3} \\
            \textit{6 July 2022} & \textit{13} & \textit{out of CA; no isotope data} \\
            \textit{8 July 2022} & \textit{14} & \textit{out of CA} \\
            \textit{11 June 2022} & \textit{15} & \textit{out of CA} \\
            \hline

            \multicolumn{3}{||c||}{\textbf{ACCLIP OSAN}} \\
            \hline
            \textit{2 Aug 2022} & \textit{1} & \textit{no DLH data} \\
            \textbf{4 Aug 2022 } & \textbf{2}  & \textbf{1, 2} \\
            \textit{6 Aug 2022} & \textit{3} & \textit{no ChiWIS data} \\
            \textbf{12 Aug 2022 }& \textbf{4}  &\textbf{ 1, 2 }\\
            \textbf{13 Aug 2022 }& \textbf{5 } & \textbf{1, 2 }\\
            \textbf{15 Aug 2022} & \textbf{6 } & \textbf{1, 2 }\\
            \textbf{16 Aug 2022 }& \textbf{7  }& \textbf{1, 2 }\\
            \textbf{19 Aug 2022 }& \textbf{8 } & \textbf{1, 2 }\\
            \textbf{21 Aug 2022} & \textbf{9 } & \textbf{1, 2 }\\
           \textbf{ 23 Aug 2022} & \textbf{10} & \textbf{1, 2 }\\
            \textbf{25 Aug 2022} & \textbf{11 }& \textbf{ 1, 2} \\
            \textbf{29 Aug 2022} & \textbf{13 }& \textbf{1, 2 }\\
            \textbf{31 Aug 2022} & \textbf{14 }& \textbf{1, 2} \\
            \textbf{1 Sept 2022} & \textbf{15 }& \textbf{1, 2} \\
            \hline
        \end{tabular}
    }
    \vspace{.3cm}
    \caption[ACCLIP and DCOTSS flight dates and corresponding flight numbers]{List of ACCLIP and DCOTSS flight dates and corresponding flight numbers using our convention, which starts counting at F1 for each campaign segment. Flights shown in this paper are in plaintext; those not shown are in italics. Flights used for quantitative comparisons or shown as highlights are in bold. Right column shows which comparison exercise each flight was used for, or explanations of why a flight was not used. Flights marked as ``3'', non-bold, are those with plumes of water vapor that are shown as gray in main text Figure 9. }
    \label{tab:campaign_dates}
\end{table}

\clearpage

\begin{figure}[h!]
  \centering
  \includegraphics[width=1\linewidth]{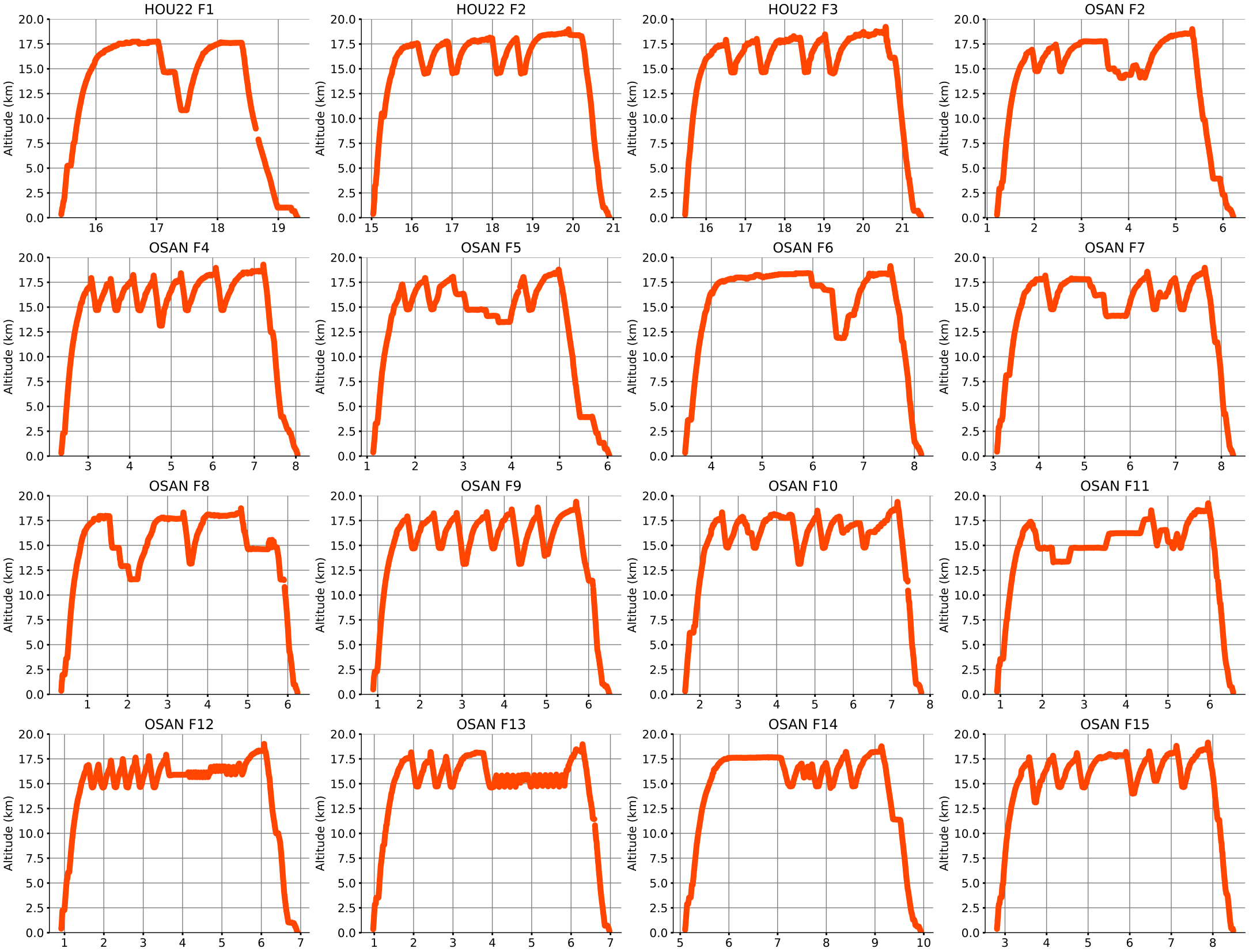}
  \caption[Altitude profiles for all flights during ACCLIP HOU22 and OSAN]{Altitude profiles for all flights during ACCLIP HOU22 and OSAN. The tropopause level during OSAN was typically $\sim$17 km.
  }
  \label{fig:supp_flight_alts}
\end{figure}

\clearpage

\begin{figure}[h!]
  \centering
  \includegraphics[width=.5\linewidth]{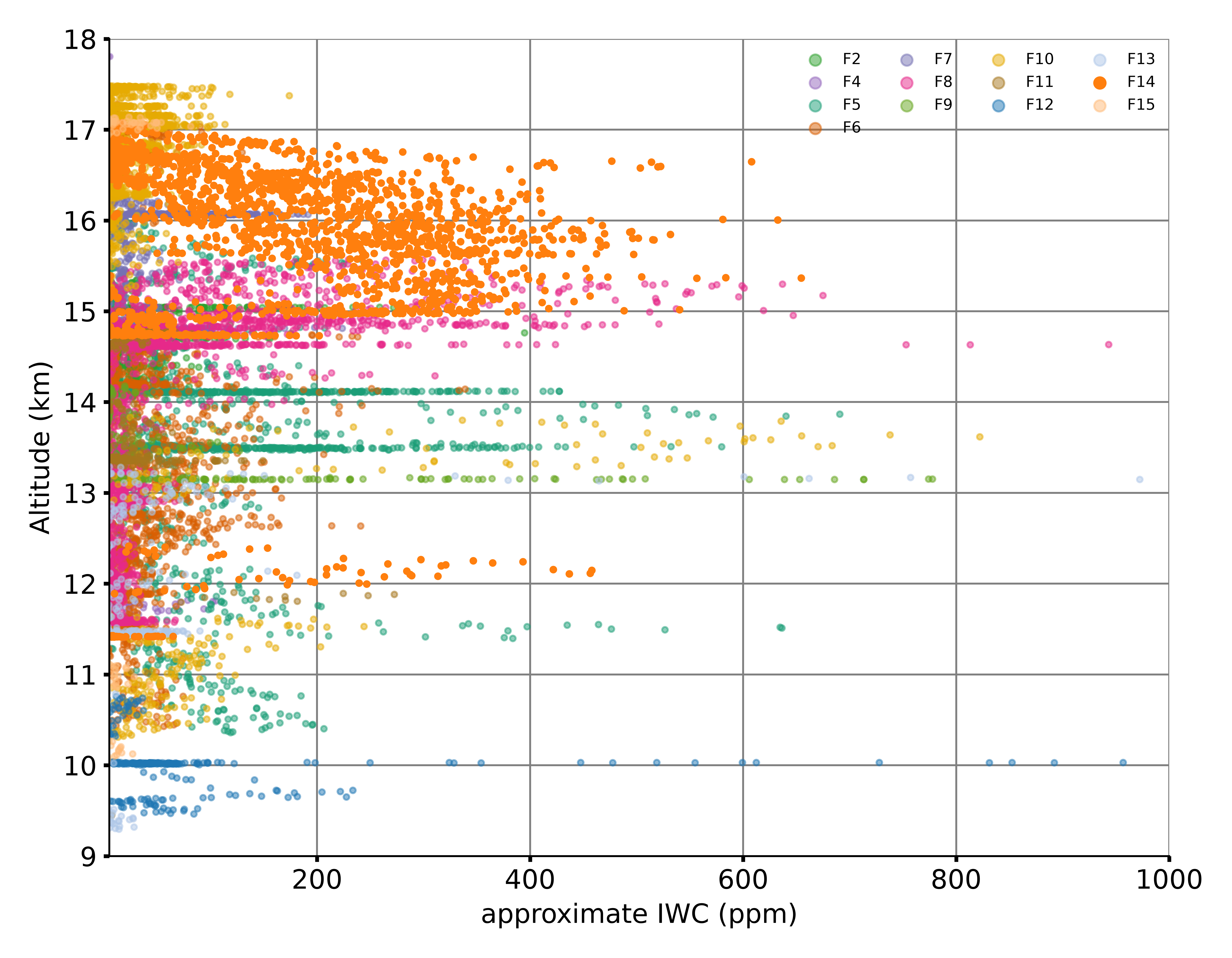}
  \caption[Estimated ice water content (IWC) during ACCLIP cloud encounters]{Estimated ice water content (IWC) during ACCLIP cloud encounters, as its equivalent water vapor mixing ratio. These values are rough estimates only; no formal IWC was reported during ACCLIP. We take number concentrations from the CAPS cloud probe in the 10--30 and 30--50 $\mu$m diameter bins and assume spherical particles with $\rho_{ice} = .917 \ \mathrm{g cm^{-3}}$. The highest near-tropopause IWC values seen on the campaign come from the first dive into tropical cyclone Hinnamnor during F14 (opaque orange dots).} \label{fig:supp_iwc}
  \end{figure}

  \begin{figure}[h!]
  \centering
  \includegraphics[width=.5\linewidth]{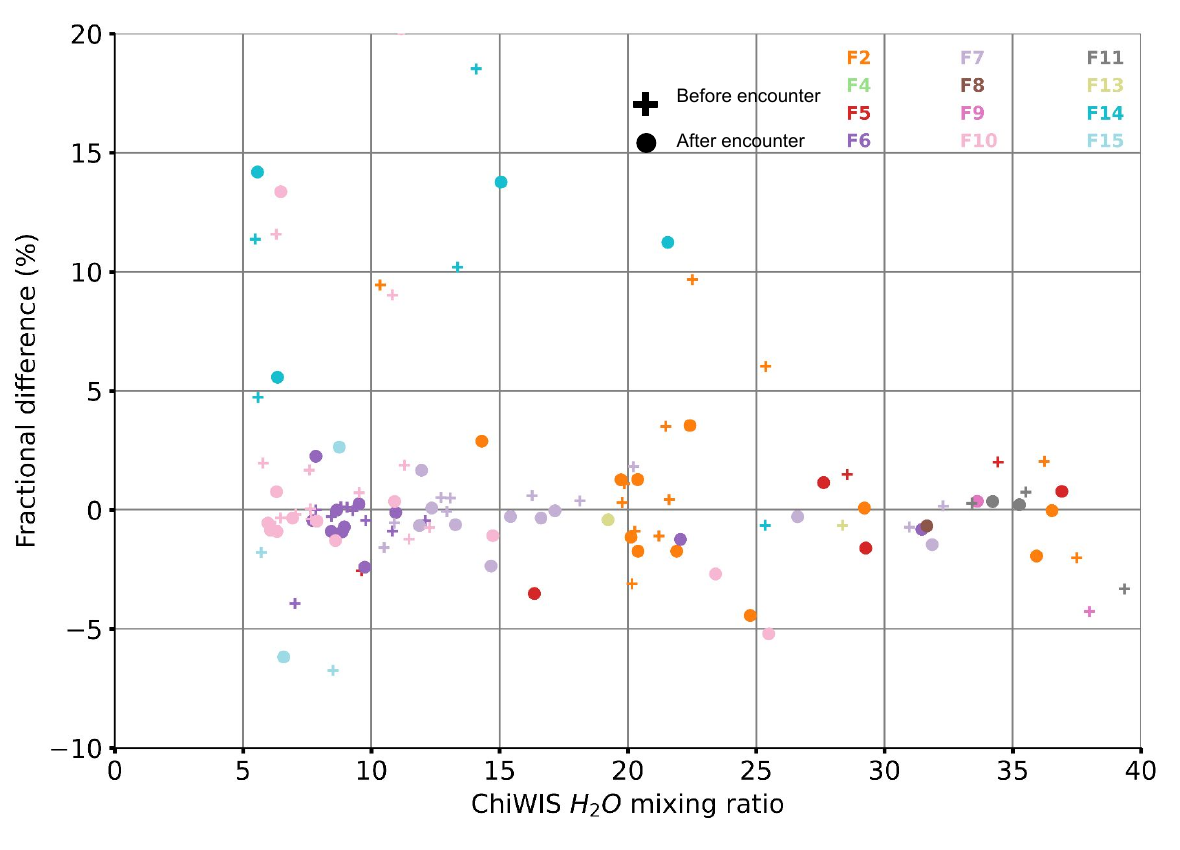}
  \caption[Fractional difference between ChiWIS and DLH after cloud encounters]{
  Fractional difference between ChiWIS and DLH after cloud encounters. We use one minute of data before the cloud encounter and one minute of data after the cloud encounter. We then calculate the difference in average fractional differences during each time period. Since there is no robust pattern, we believe that the inhalation seen during F14 is not a usual occurrence.
  } \label{fig:supp_after_cloud_encounters}
  \end{figure}

  \clearpage

  \begin{figure}[h!]
  \centering
  \includegraphics[width=.6\linewidth]{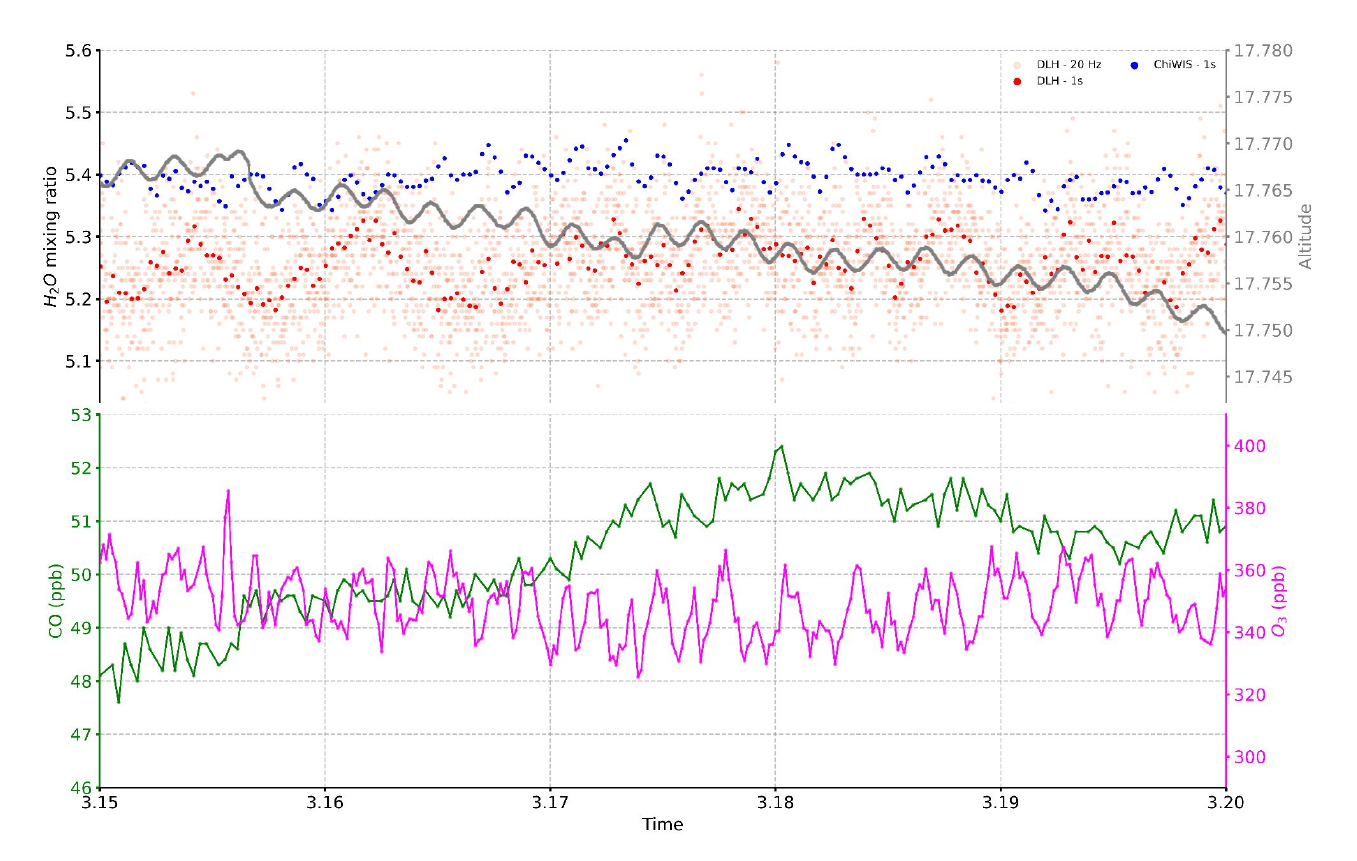}
  \caption[Timeseries used to calculate realized instrument precision for ChiWIS and DLH]{The 3-minute segment of OSAN F2 that we use to calculate realized instrument precision for ChiWIS and DLH water vapor, with DLH 20 Hz water vapor (coral) and 1s (red); ChiWIS 1s (blue); ozone 0.5 s (pink); and CO 1s (green). The aircraft is flying level in the stratosphere at 17 km, but the autopilot produces an altitude oscillation of $\sim$0.2 meters on a timescale of $\sim$9s. ChiWIS variations are correlated with this motion, but DLH water shows a lower-frequency variation ($\sim$30 s) of $\sim$0.1 ppmv or 2\%. We conservatively treat both as noise and estimate 1s precisions of 23 and 39 ppbv for ChiWIS and DLH, respectively, and 100 ppbv for 20 Hz DLH.
  }
  \label{fig:f2_prec}
\end{figure}

  \begin{figure}[h!]
  \centering
  \includegraphics[width=.6\linewidth]{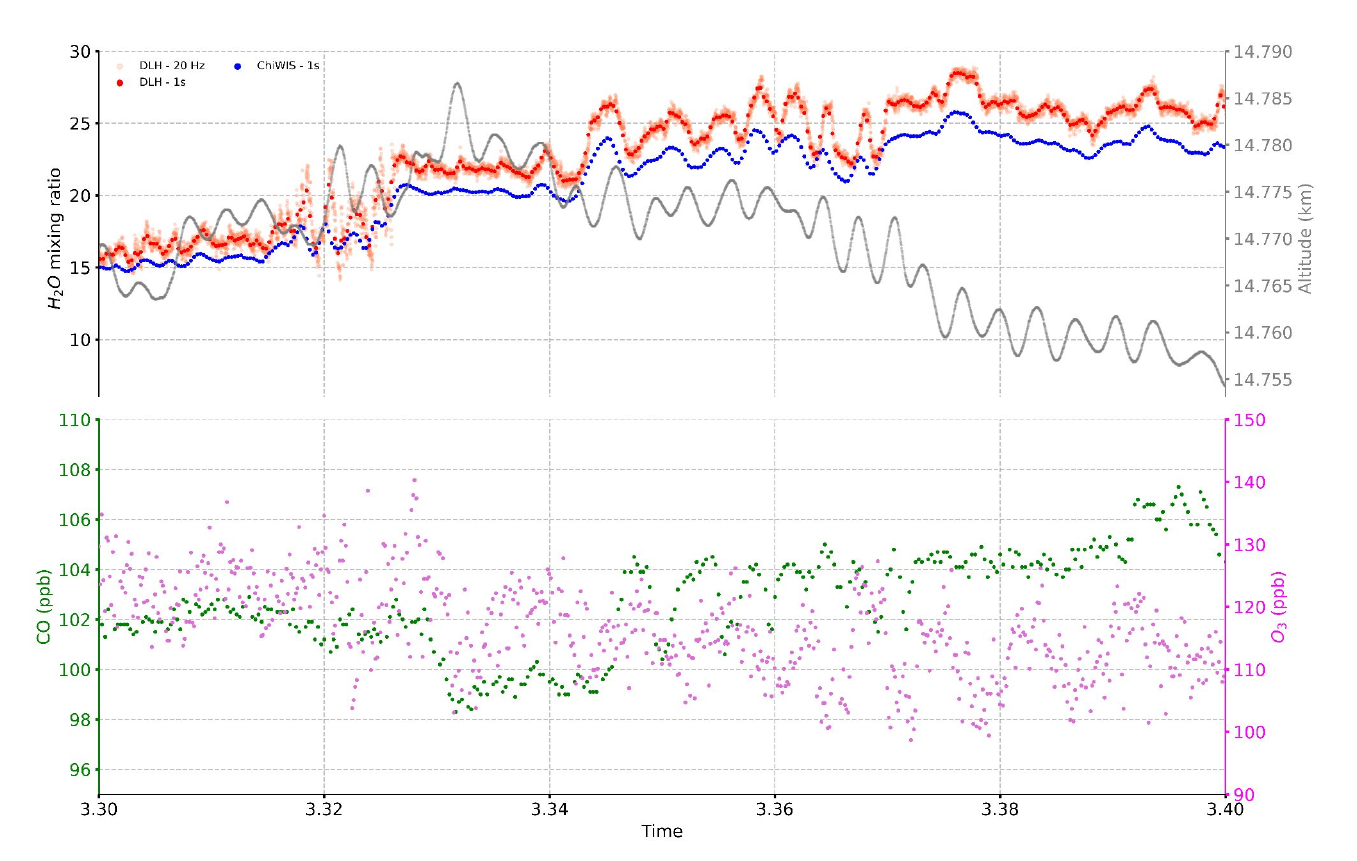}
  \caption[Example of small-scale variation in the troposphere]{An example segment of F11 (14.7 km) that we use to determine that the small-scale variation in the troposphere is real. Color scheme as in Fig.\ \ref{fig:f2_prec}. Both instruments show large (>10\%) fluctuations of water vapor on timescales of $\sim$ 15s that are clearly real and in some cases are correlated with CO. ChiWIS fluctuations are somewhat damped, implying an effective time constant longer than 1 second.
  }\label{fig:supp_f11_trop}
  \end{figure}

\clearpage

\begin{figure}[h!]
  \centering
  \includegraphics[width=1\linewidth]{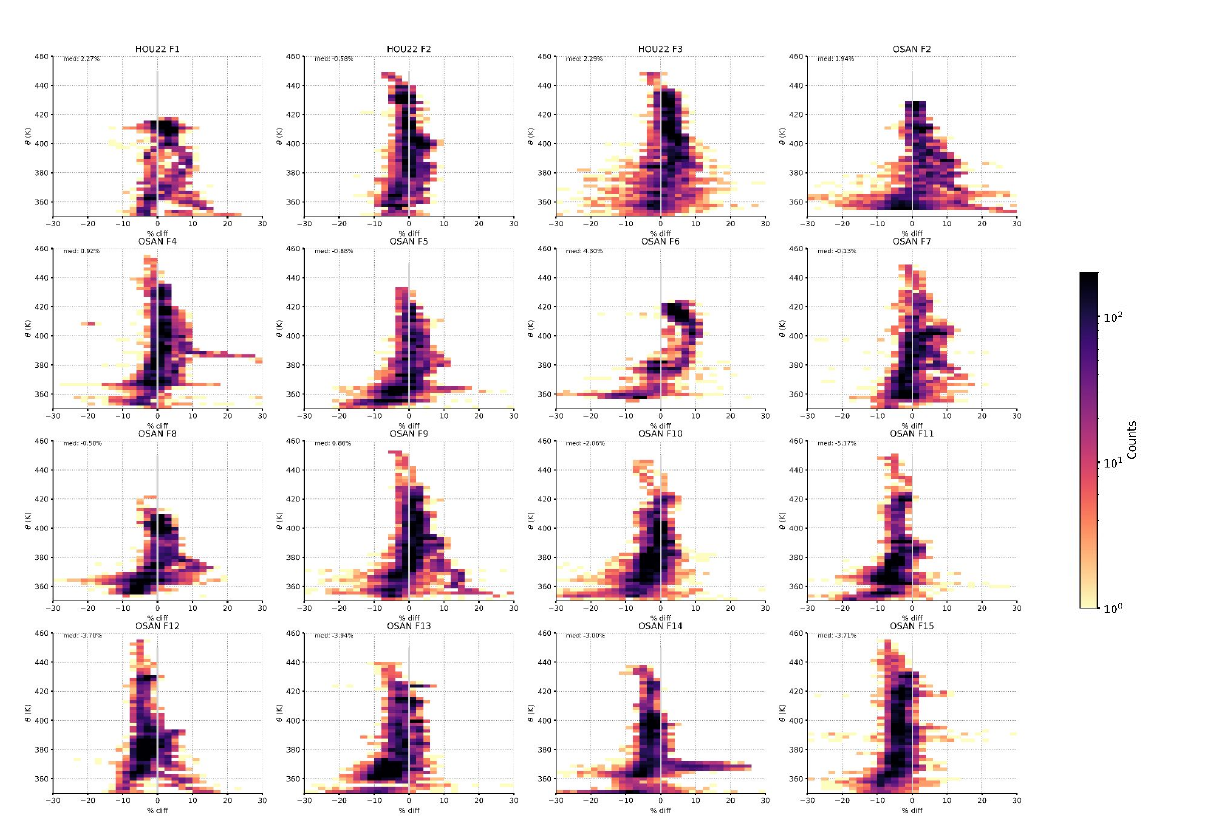}
  \caption[2-D heatmaps of fractional difference between ChiWIS and DLH]{2-D heatmaps of fractional difference between ChiWIS and DLH, as a function of potential temperature, as in the main text Figure 4 but for individual ACCLIP 2022 flights (both Houston and Osan). The number in the top left corner of each panel shows the median percent difference for that flight, for all data at $\theta$ > 350 K. The ``C-shaped'' altitude-dependent effect, with DLH wetter at the highest altitudes and in the troposphere, is present throughout the campaign. The large positive excursion (ChiWIS wetter) on F14 is ChiWIS sublimating ice particles during dives into tropical cyclone Hinnamnor.
  Cases with paired positive and negative excursions (e.g.\ F15) likely reflect residual timing differences on dives. Between F10 and F11 there is a clear shift in instrument performance with DLH becoming relatively wetter; this shift motivates division of the campaign into OSAN1 (F1 -- F10) and OSAN2 (F11 -- F15).}
  \label{fig:supp_per_diff_pot_temp_per_flight}
\end{figure}

\begin{figure}[h!]
  \centering
  \includegraphics[width=1\linewidth]{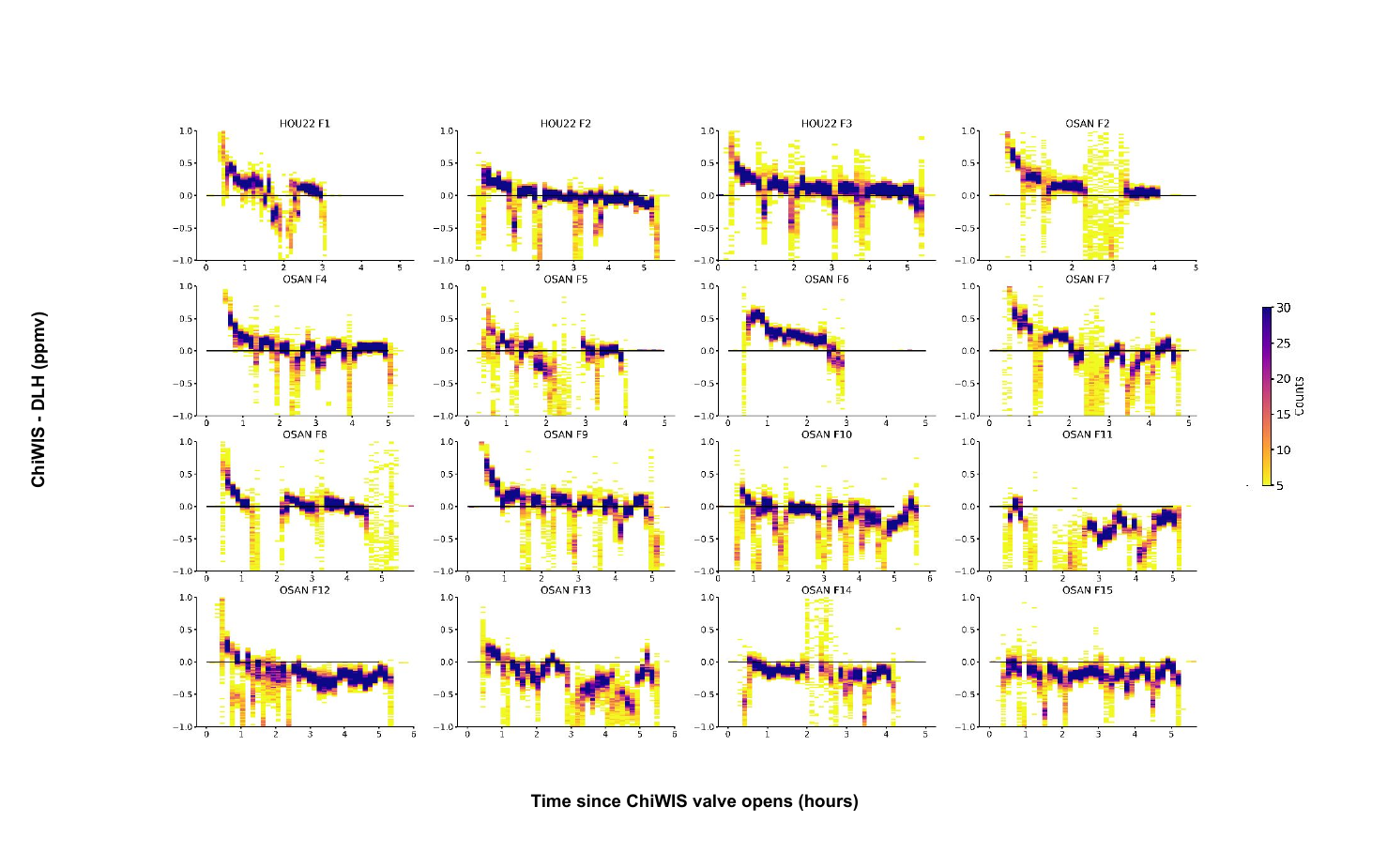}
  \caption[Absolute difference between ChiWIS and DLH mixing ratio measurements as a function of hours since ChiWIS valves open during 2022]{Absolute difference between ChiWIS and DLH mixing ratio measurements as a function of hours since ChiWIS valves open, for each HOU22 and OSAN science flight. The downward trend is ChiWIS contamination lessening over time. There is a clear shift in relative instrument performance between F10 and F11, with ChiWIS becoming relatively drier; this shift motivates division of the campaign into OSAN1 (F1 -- F10) and OSAN2 (F11 -- F15).}\label{fig:supp_drying_each_flight}
\end{figure}

\begin{figure}[h!]
  \centering
  \includegraphics[width=.95\linewidth]{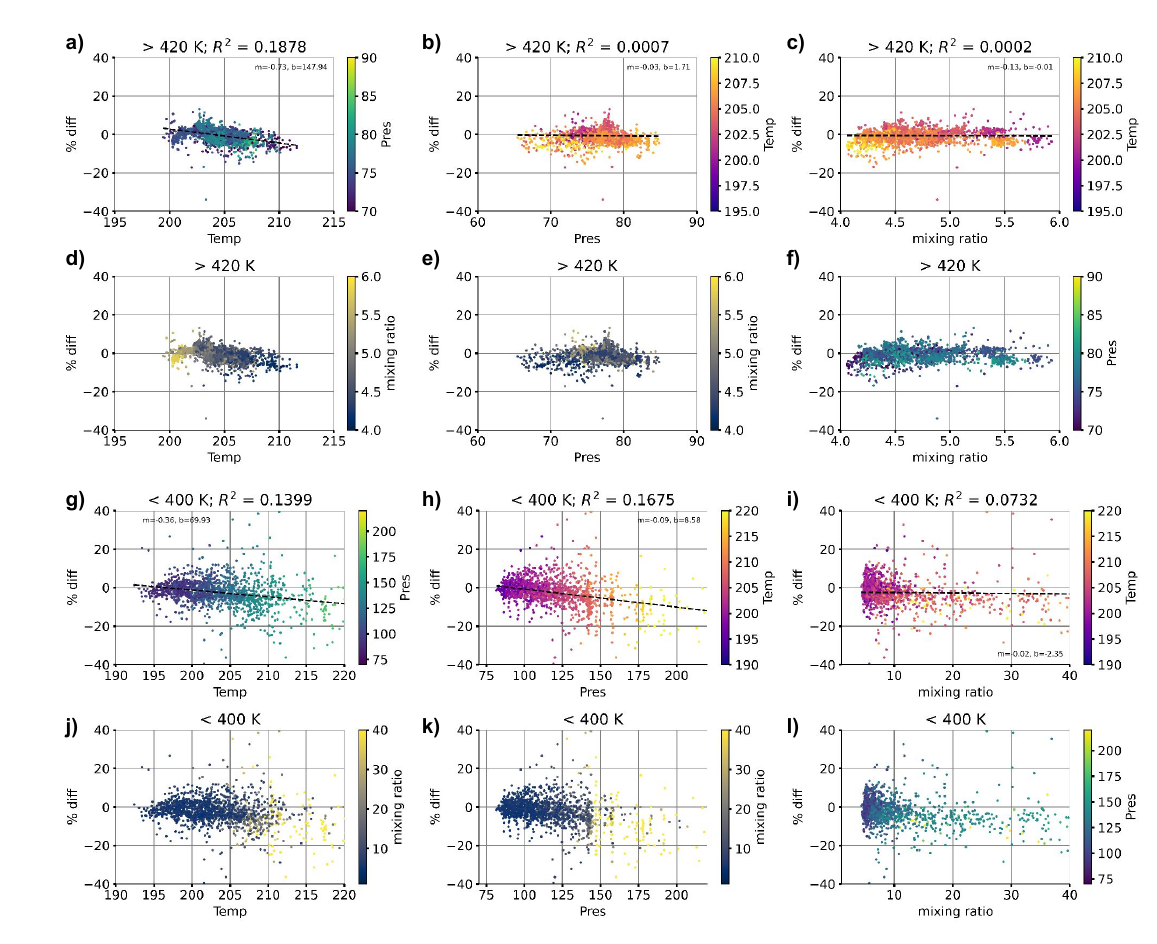}
  \caption[Altitude-dependent discrepancy diagnostics between ChiWIS and DLH in the stratosphere]{Diagnostic plots to investigate the driver of the altitude-dependent discrepancy between ChiWIS and DLH, in the stratosphere (\textbf{a-f}, above 420 K) and troposphere (\textbf{g-l}, below 400 K). Panels show percent difference as a function of temperature, pressure, and mixing ratio, colored by each of the remaining two variables. All three variables are correlated, but above 420 K, temperature dependence seems to be the driver, and below 400 K, either temperature or pressure might be the driver. Surprisingly, mixing ratio does not seem to be the driver of discrepancy in either regime. } \label{fig:supp_diag_low_high}
\end{figure}

\begin{figure}[h!]
  \centering
  \includegraphics[width=.6\linewidth]{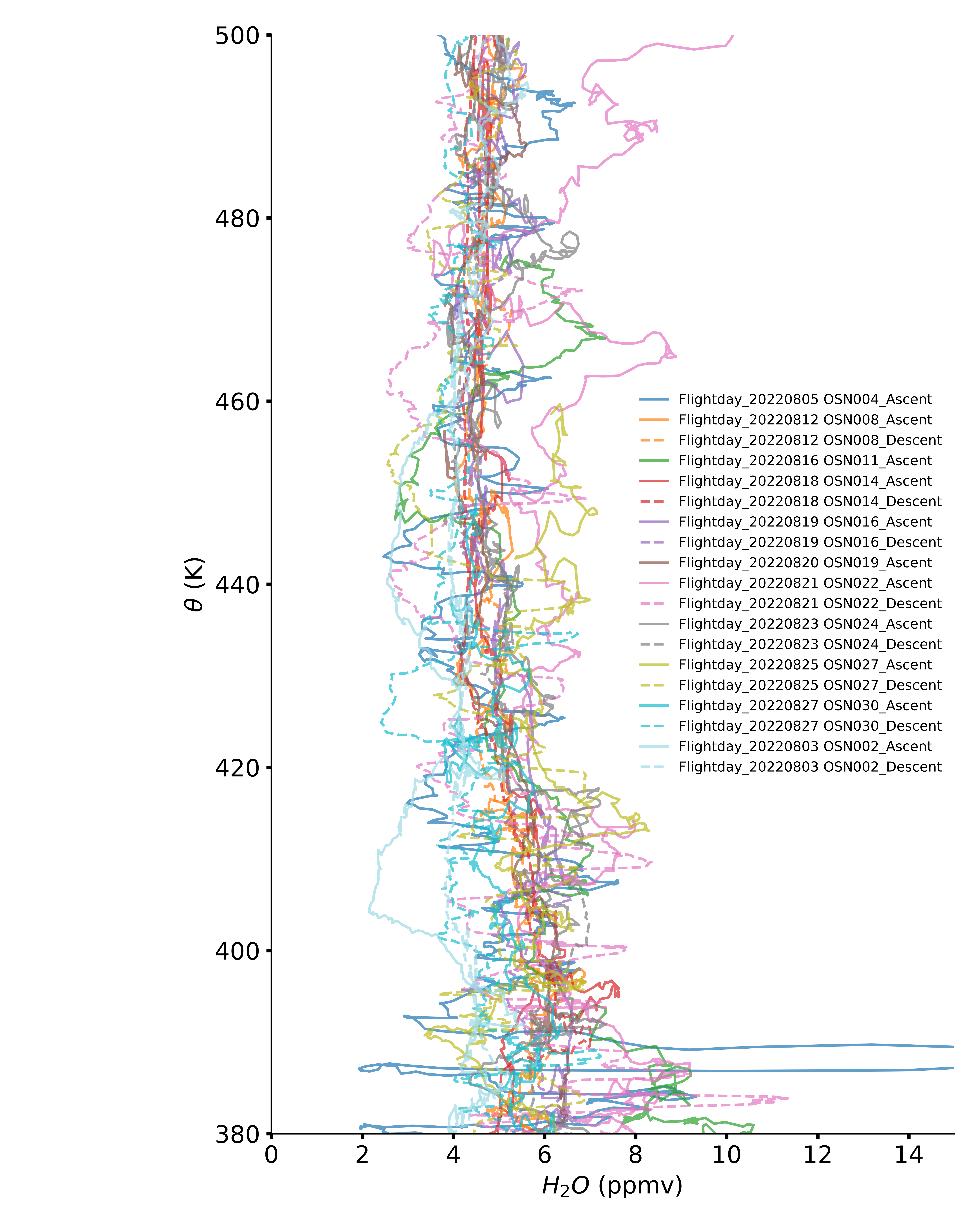}
  \caption[Individual CFH balloon profiles during ACCLIP]{Individual balloon profiles taken during the ACCLIP campaign, for all soundings which provided water vapor mixing ratio measurements. Solid lines denote ascents; dashed lines denote descents. The highest water excursion (pink line) at high altitudes is seen on 21 August 2022.} \label{fig:supp_balloon}
\end{figure}

\clearpage

\begin{figure}[h!]
  \centering
  \includegraphics[width=.9\linewidth]{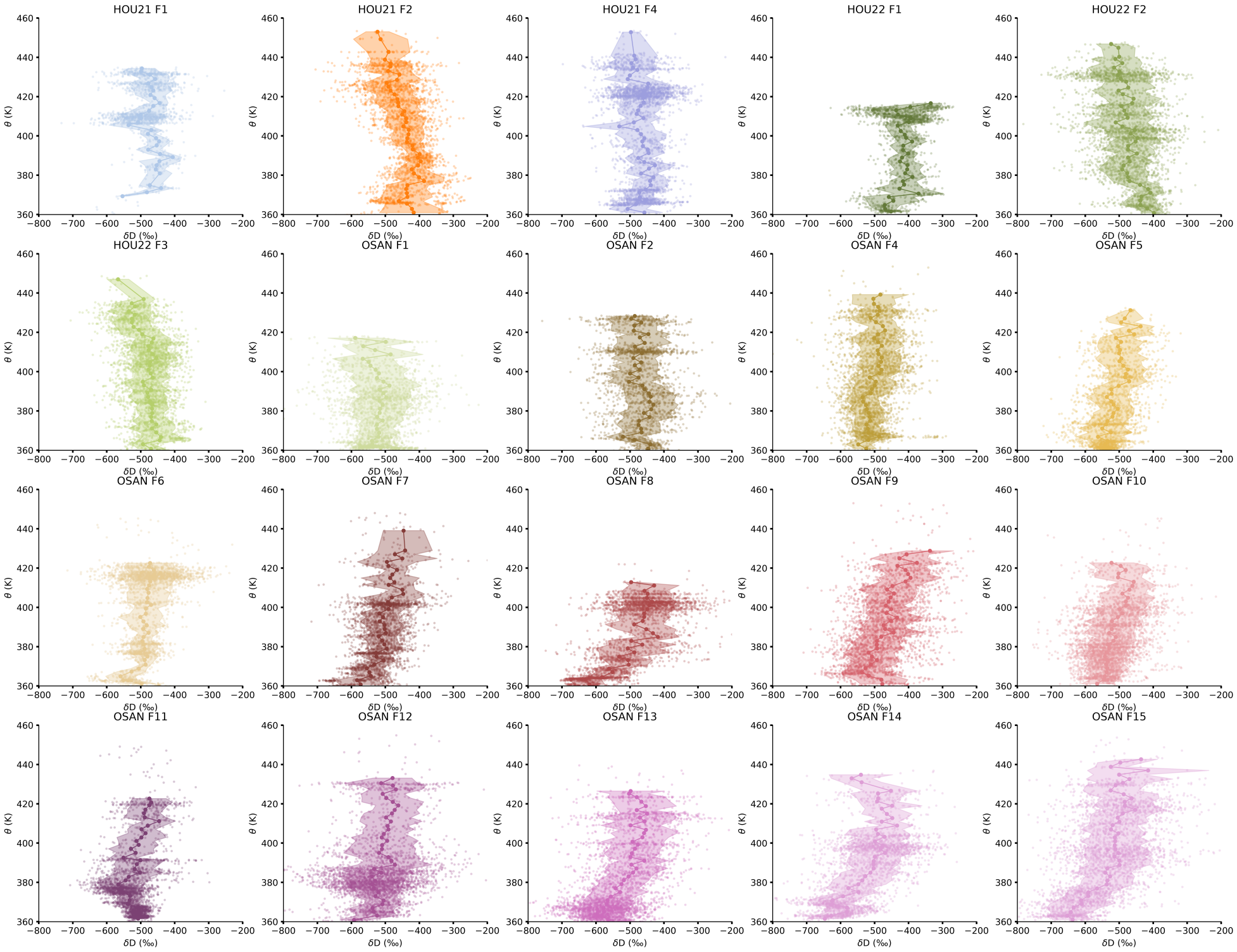}
  \caption[ChiWIS measurements of 5s water vapor composition from the 20 total flights during ACCLIP 2021 and 2022]{ChiWIS measurements of 5s water vapor composition ($\delta$D) from the 20 total flights during ACCLIP 2021 and 2022 when it reported data (including OSAN F1, when DLH did not return data). Dots and lines show mean profiles in 2 K $\theta$ bins. Profiles show significant flight-to-flight variations in the troposphere, likely reflecting the effects of convection, but are consistent in the stratosphere.} \label{fig:supp_chi_dd}
\end{figure}

\begin{figure}[h!]
  \centering
  \includegraphics[width=.6\linewidth]{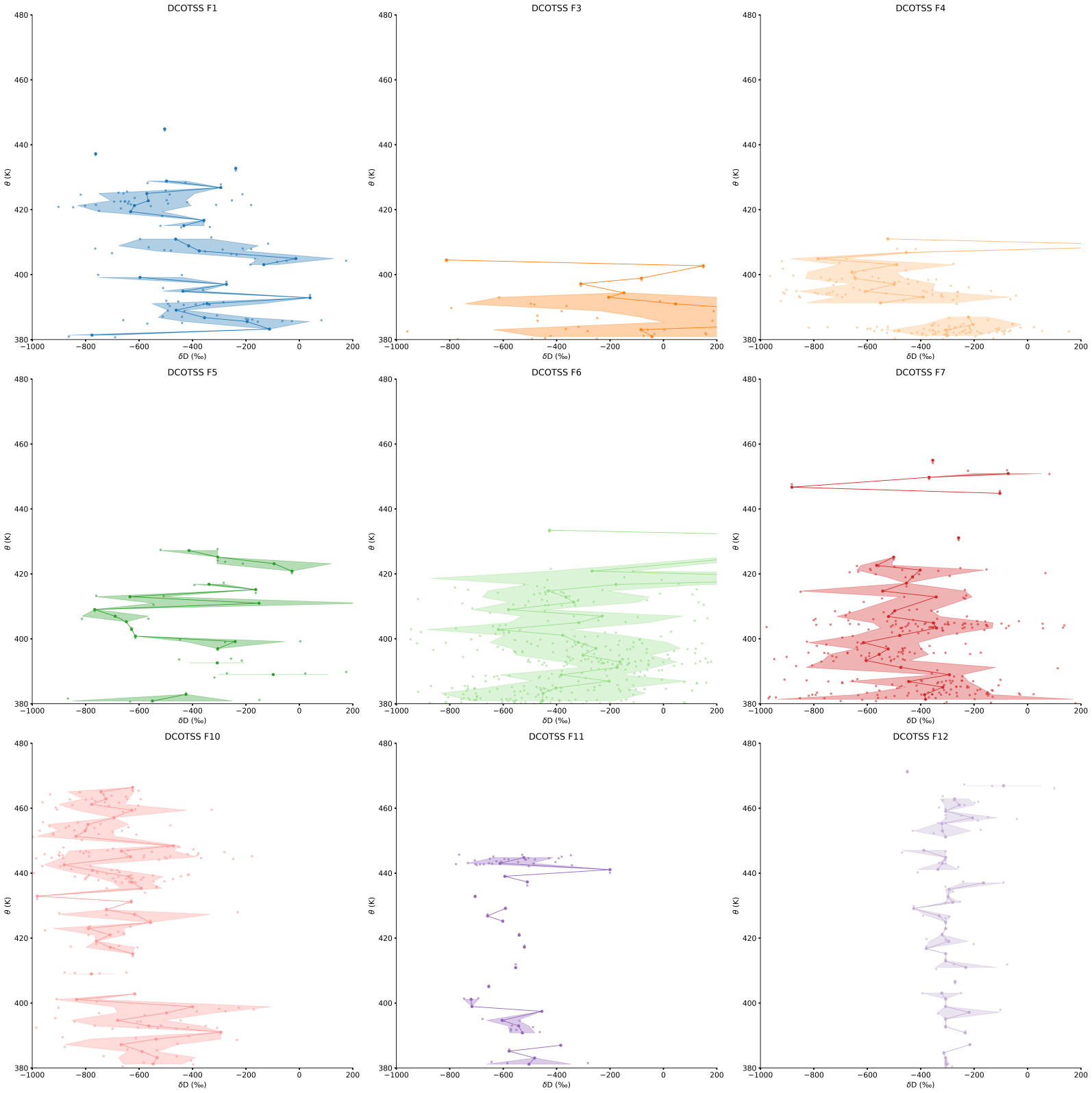}
  \caption[HWI measurements of 10s total water isotopic composition from the 9 flights during DCOTSS 2022 used in intercomparison exercise \#3]{HWI measurements of 10s total water isotopic composition ($\delta$D) from the 9 flights during DCOTSS 2022 used in intercomparison exercise \#3. Dots and lines show mean profiles in 2 K $\theta$ bins; we show only bins with 5 or more data points: HWI measurements have gaps and often omit higher altitudes. Where isotopic data are reported, the median sample altitude is 15.1 km. Profiles vary strongly flight-to-flight even in the stratosphere. Some extremely high $\delta$D values (spurious points up to $\sim 1000 - 3000$ \textperthousand) \ are not included).} \label{fig:supp_hwi_dcotss_2022}
\end{figure}

\begin{figure}[h!]
  \centering
\includegraphics[width=.9\linewidth]{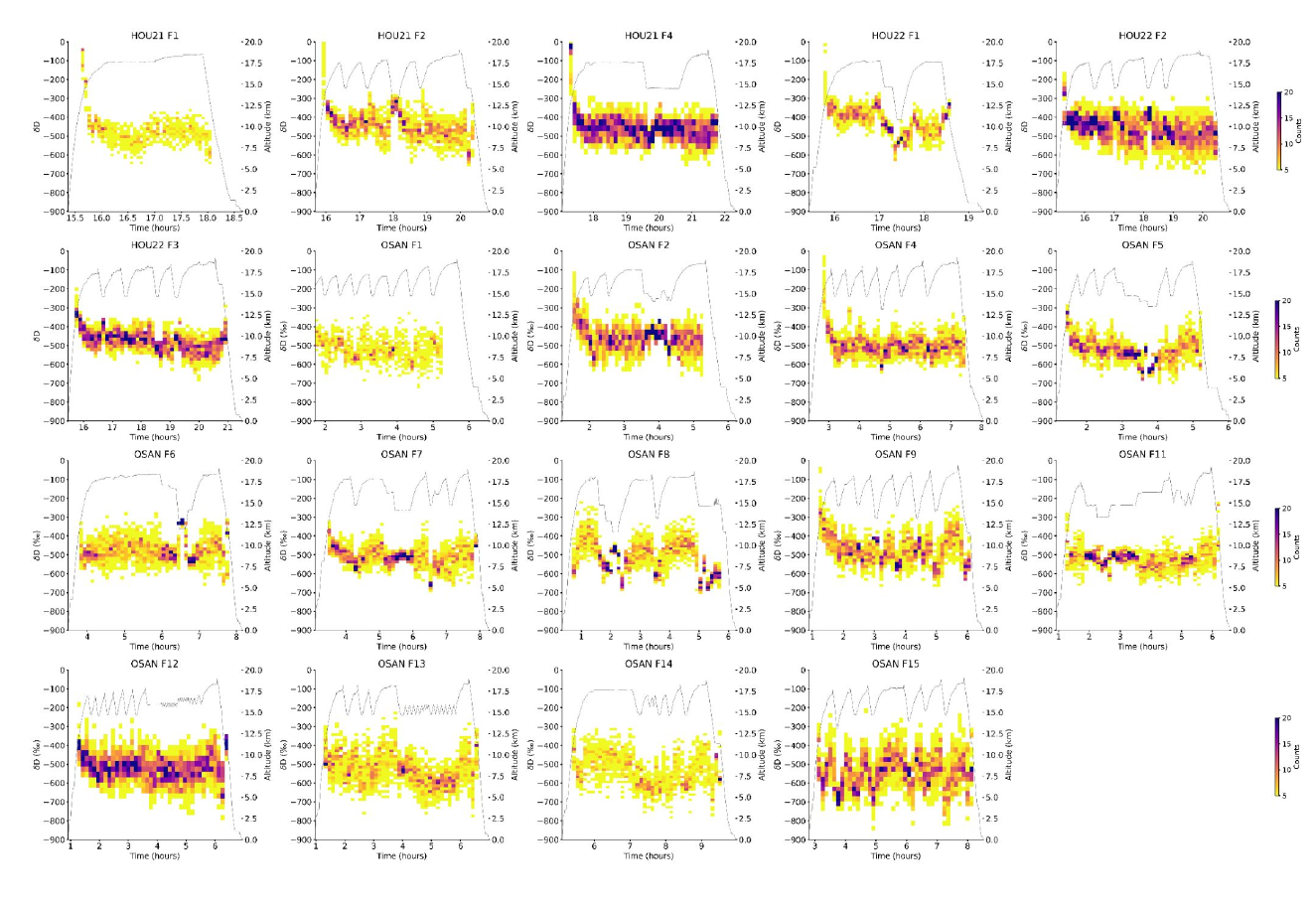}
  \caption[ChiWIS measurements of water vapor isotopic composition as a function of time from the 20 total flights during ACCLIP HOU21, HOU22, and OSAN]{ChiWIS measurements of water vapor isotopic composition as a function of time from the 20 total flights during ACCLIP HOU21, HOU22, and OSAN for which ChiWIS data is archived. The grey line shows the altitude of the aircraft.} \label{fig:supp_chi_dd_contam}
\end{figure}

\begin{figure}[h!]
  \centering
  \includegraphics[width=1\linewidth]{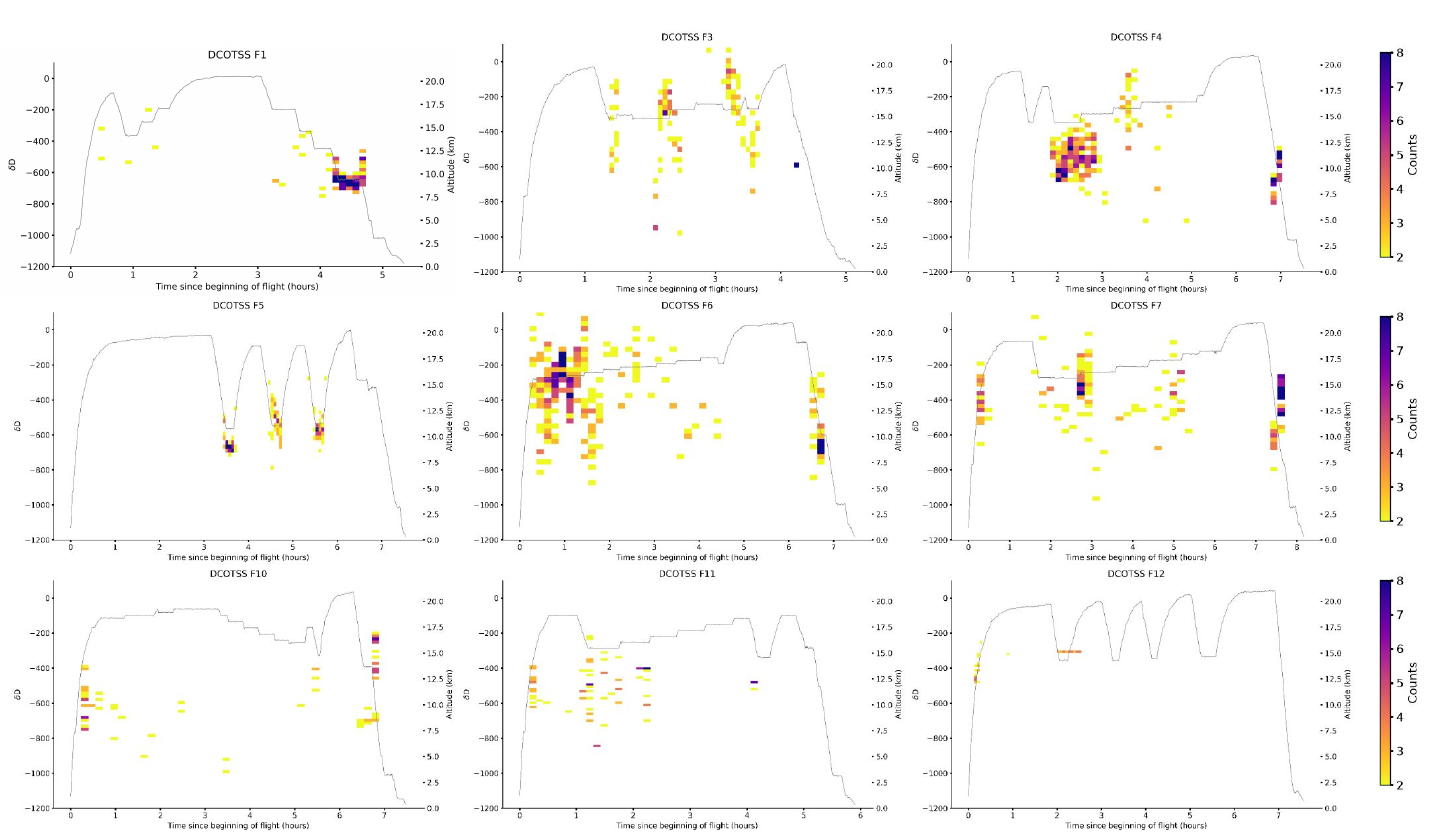}
  \caption[HWI measurements of isotopic composition as a function of time for flights during DCOTSS Midwest 2022 used in comparison exercise \#4]{HWI measurements of isotopic composition as a function of time for flights during DCOTSS Midwest 2022 used in comparison exercise \#4. The grey line shows the altitude of the aircraft.}
  \label{fig:supp_flight_alts_dd_dcotss}
\end{figure}

\end{document}